\pdfoutput=1
\documentclass[aps,prl,twocolumn,superscriptaddress,amsmath,amssymb,reprint]{revtex4-2}

\usepackage{amsmath,amssymb,bm}
\usepackage{graphicx}
\usepackage{microtype}
\usepackage{booktabs}
\usepackage{float}
\usepackage{xcolor}
\usepackage[colorlinks=true,linkcolor=blue,citecolor=blue,urlcolor=blue]{hyperref}

\newcommand{\figfile}[2]{%
  \IfFileExists{#1}{\includegraphics[width=#2]{#1}}%
  {\fbox{\parbox[c][0.45#2][c]{0.95#2}{\centering\small\ttfamily upload \detokenize{#1}}}}}

\newcommand{\Ms}{M_{\mathrm{s}}}
\newcommand{\He}{H_{\mathrm{e}}}
\newcommand{\Heff}{H_{\mathrm{eff}}}
\newcommand{\gam}{\gamma_{\mathrm{g}}}
\newcommand{\wm}{w_{\mathrm{m}}}
\newcommand{\Lm}{L_{\mathrm{m}}}
\newcommand{\Vm}{V_{\mathrm{m}}}
\newcommand{\LR}{L_{\mathrm{R}}}
\newcommand{\AR}{A_{\mathrm{R}}}
\newcommand{\tR}{t_{\mathrm{R}}}
\newcommand{\kex}{\kappa_{\mathrm{ex}}}
\newcommand{\cd}{c_0^{\dagger}c_0}
\newcommand{\bb}{\big(b+b^{\dagger}\big)}
\newcommand{\Ell}{\Big(1+\frac{4\pi\Ms}{\textcolor{black}{\Heff}}\Big)}

\begin{document}

\title{Kerr-cancelled magnomechanics at the nanoscale}

\author{N. Gajurel}
\affiliation{School of Physics, Engineering and Technology, University of York, York, YO10 5DD, UK}
\author{H. Brown}
\affiliation{School of Physics, Engineering and Technology, University of York, York, YO10 5DD, UK}
\author{I. Wilson-Rae}
\affiliation{School of Physics, Engineering and Technology, University of York, York, YO10 5DD, UK}
\author{S. A. Cavill}
\email{stuart.cavill@york.ac.uk}
\affiliation{School of Physics, Engineering and Technology, University of York, York, YO10 5DD, UK}

\date{\today}

\begin{abstract}
Magnomechanical systems offer unprecedented tunability via external magnetic fields, yet their integration into scalable quantum technologies has been fundamentally bottlenecked by the reliance on macroscopic, millimeter-scale yttrium iron garnet (YIG) spheres. Miniaturizing cavity magnomechanics increases the magnon--phonon coupling $g_{mb}$ but also the magnon Kerr coefficient $K\propto1/V_m$, which caps the linear-regime cooperativity at $C\lesssim g_{mb}^2/2|K|\kappa_b$. For a YIG nanomagnet on a GGG cantilever, shape and cubic anisotropy give Kerr terms of opposite sign that cancel when the beam is rotated $\approx$ $11^\circ$ from [100]. This reduces $|K|$ by 57-fold, raises $C$ from 0.25 to 8-11 and cools a 5.65~MHz mechanical mode from 73 to about 6 - 8
phonons. Ground-state cooling requires $Q_b \gtrsim 4\times10^4$ and is robust to changes in
magnon damping.
\end{abstract}

\maketitle

%% ---------------------------------------------------------------- INTRODUCTION
\textit{Introduction.} The interaction of light with matter is a major area of interest in condensed matter and quantum physics. In recent years, the use of this interaction for quantum information processing has gained pace, especially in the context of coherent interconversion in hybrid systems \cite{Aspelmeyer20141391}. In this process, information is transferred coherently from one degree of freedom to another \cite{An2023} with the cooperativity (C) the key figure of merit that measures the coherent coupling rate compared with the geometric mean of the decay rates.   Radiation \cite{Gigan200667} or electromechanical forces \cite{Teufel2011}, can be used to couple phonons with optical or microwave photons, and has led to the field of optomechanics in which mechanical oscillators are used to mediate quantum state transfer \cite{PhysRevA.93.062339}. However, while photons have been widely explored for the development of these hybrid systems, the supported resonant frequencies are dependent on the geometry of the device, with little scope offered to change this. Magnons, the quanta of spinwaves, have also been proposed and experimentally demonstrated as an alternative route to coherently interconvert between various subsystems including microwave and optical photons \cite{Tabuchi2014,Zhang2014,Hisatomi2016}, superconducting qubits \cite{Tabuchi2015} and phonons \cite{Zhang2016,Shen2022b}. Importantly, magnons provide exquisite tuneability, via the applied magnetic field,
that is lacking in optomechanical analogues; the magnon
frequency is dictated by the experimentally controllable
magnetic field. In recent years the magnetostrictive coupling between a uniform magnon mode and a mechanical mode~\cite{Zhang2016,Potts2021,Li2018} has been used to demonstrate magnomechanically induced transparency, parametric amplification~\cite{Zhang2016} and dynamical backaction~\cite{Potts2021,Potts2023} with 250-$\mu$m yttrium iron garnet (YIG) spheres inside three-dimensional microwave cavities. YIG has low loss for various collective oscillations including magnons, acoustic phonons and microwave photons making it an ideal material to explore these interactions. The low magnon loss is encapsulated in the Gilbert damping parameter, $\alpha$, and is of the order of 10$^{-5}$ in bulk YIG and 10$^{-4}$ in thin films \cite{PhysRevB.109.134432}. The reason for the lowest magnetic damping of any known material stems from the fact that (a) all the Fe ions are in a $d^5$ configuration so that, to first order, the orbital moment is zero \cite{Cheshire2022} and (b) eddy current damping is negligible for this magnetic insulator. In these large scale systems, the single magnon--phonon coupling is only $g_{mb}/2\pi \sim 10$~mHz, with the device occupying cubic centimeter volumes. 
The natural route to stronger coupling and on-chip integration is miniaturization. However, this meets a significant obstacle -  the magnon Kerr coefficient $K$, which arises from magnetic anisotropy and scales as $1/V_m$~\cite{Wang2016}. It limits the number of magnons ($n_m$) that can be driven before the magnon frequency shifts by its own linewidth, and with it the enhanced coupling $G = g_{mb}\sqrt{n_m}$.

In this Letter, we present a scalable hybrid system that overcomes many of the problems associated with recent magnomechanical implementations. By engineering a magnetic structure on a micro electro-mechanical system, the phonon and magnon variables are effectively separated allowing independent control of the frequencies. In addition we find that the Kerr limit, rather than $g_{mb}$ or the available drive power, sets the cooperativity of a nanoscale magnomechanical device. By carefully engineering the orientation of the mechanical beam, relative to the cubic axes of the material, the two terms that contribute to $K$ can be made to cancel. Kerr-cancellation applied to a $4\,\mu\text{m}\times650\,\text{nm}\times40\,\text{nm}$ YIG structure on a gadolinium gallium garnet (GGG) cantilever, a magnetic volume $10^8$ times smaller than that of Ref.~\cite{Zhang2016}, increases the linear-regime cooperativity by $\approx$ 50-fold, giving $C \approx$ 8-11, and bringing phonon ground-state cooling within reach of realistic mechanical quality factors.

%% ---------------------------------------------------------------- DEVICE & HAMILTONIAN
\begin{figure}[t]
\centering
\includegraphics[width=0.8\linewidth]{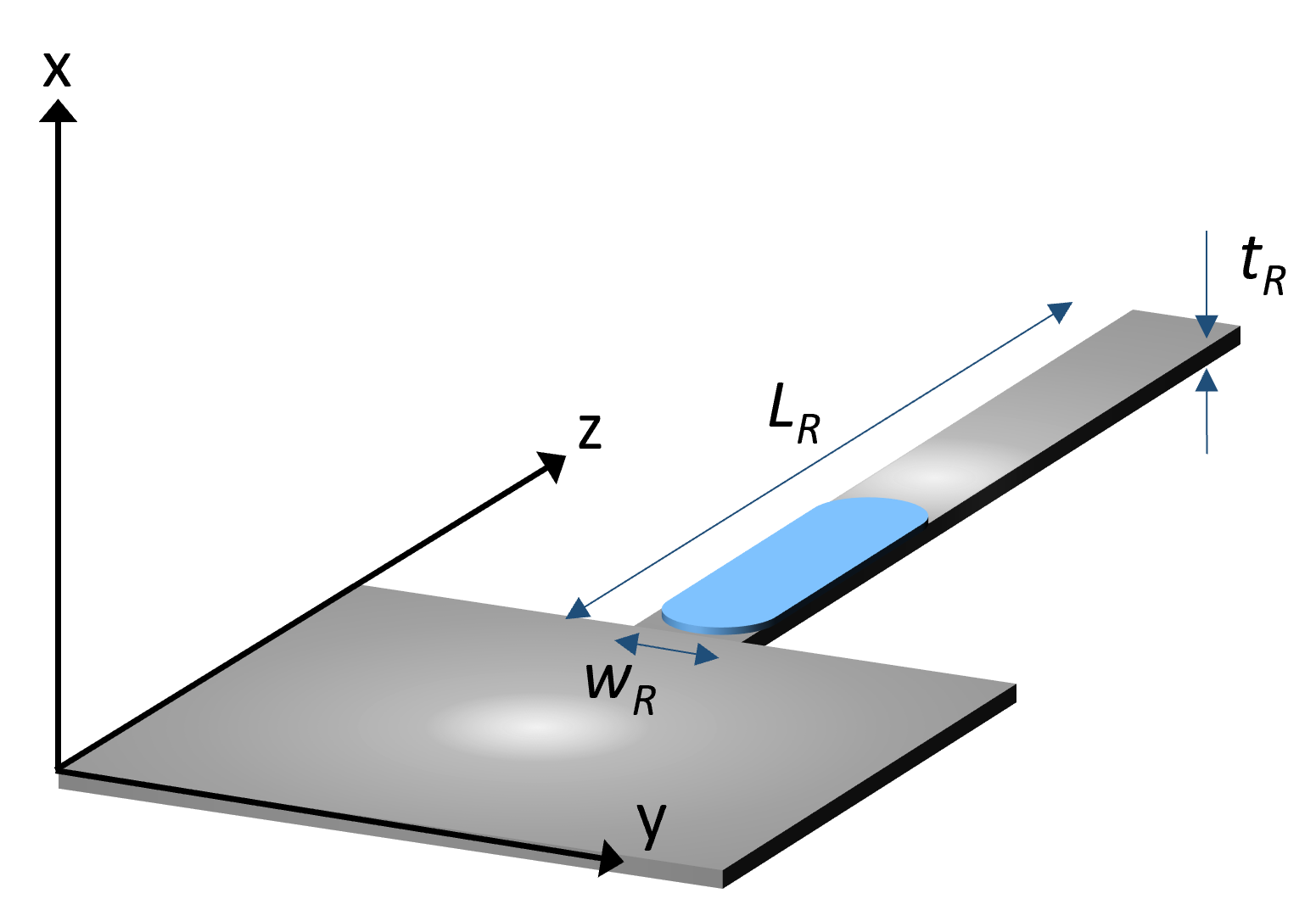}
\caption{Proposed device. A (001) YIG film (blue, $L_m\times w_m\times t_m = 4\,\mu\text{m}\times650\,\text{nm}\times40\,\text{nm}$) is grown epitaxially on a GGG cantilever ($L_R = 8\,\mu$m, $w_R = 650$~nm) with an asymmetric bow-tie cross section~\cite{SM}, and extends from the clamp. A superconducting lumped-element resonator (not shown) is flip-chip mounted above the film. The beam axis $z$ is rotated by $\phi$ from [100] in the film plane, and the bias field ${H_e}$ is applied at $\phi_H$ from [100].}
\label{fig:device}
\end{figure}
\textit{Device and model.} We focus on the long-wavelength magnon modes (dipolar waves) of a thin magnetic film having a transverse profile across the thickness that becomes constant as the in-plane wavevector \textbf{\textit{q}} tends to zero, which we will refer to as "Kittel-like" modes. In particular, we consider a rectangular thin film structure of YIG (with rounded ends) with dimensions $t_m \times w_m \times L_m$ (neglecting the rounding) such that $t_m \ll w_m \ll L_m$ subjected to an external in-plane (homogeneous) magnetic field of magnitude $H_e$ inducing saturation. The thin-film structure is monolithic with a supporting beam of gadolinium gallium garnet (GGG) so that the long-wavelength magnon modes couple parametrically (via magnetostriction) to the 
first flexure mode of the beam ($\omega_b/2\pi = 5.654$~MHz). \textcolor{black}{Among
the magnon modes we choose the one whose long wavelength cut-off is closest to the Kittel mode, since it maximises the magnetostrictive coupling.} The device is shown in Fig.~\ref{fig:device}. The magnon mode of the magnetic nanostructure, whose frequency ($\omega_m$) is computed from the
macrospin model including shape and cubic anisotropy~\cite{SM}, hybridizes with a
superconducting lumped-element resonator ($\omega_m \approx \omega_a = 2.6$~GHz) placed $\approx1.6\,\mu$m above it. In the frame of the drive at $\omega_d$ ($\hbar = 1$),
\begin{align}
\hat H ={}& \Delta_a\hat a^\dagger\hat a + \Delta_m\hat m^\dagger\hat m + \omega_b\hat b^\dagger\hat b + g_{ma}(\hat a^\dagger\hat m + \hat m^\dagger\hat a) \nonumber\\
&+ g_{mb}\,\hat m^\dagger\hat m(\hat b + \hat b^\dagger) + K(\hat m^\dagger\hat m)^2 + K_2(\hat m^\dagger\hat m)^3 \nonumber\\
&+ \varepsilon_d\sqrt{2\kappa_{ex}}\,(\hat a + \hat a^\dagger),
\label{eq:H}
\end{align}
with $\Delta_{a,m} = \omega_{a,m} - \omega_d$. Here $\kappa_{a}$, $\kappa_m$ and $\kappa_b$ denote amplitude (half-width) decay rates, $\kappa_{ex}$ is the port coupling to the resonator and $\epsilon_d^2 = P_d/\hbar\omega_d$. The magnon--photon coupling is set by the zero-point field of the resonator at the film, $g_{ma} = \epsilon^{1/4}\gamma B_{\rm zpf}\sqrt{S/2}$, where $S = M_sV_m/\gamma\hbar = 1.1\times10^9$ and $\epsilon$ is the out-of-plane to in-plane stiffness ratio of the precession~\cite{SM}. We choose $2g_{ma} = \omega_b$ ($g_{ma}/2\pi = 2.83$~MHz, a single-spin coupling of 60~Hz, below the 263~Hz demonstrated in Ref.~\cite{Hou2019}), so that the magnon--photon polaritons are split by exactly one mechanical frequency.

The magnon--phonon coupling follows from the magnetoelastic energy $U_{me} = (1+\nu)\varepsilon[B_2(\bm\alpha\cdot\mathbf n)^2 + (B_1 - B_2)\sum_i\alpha_i^2n_i^2]$ of a beam bent along $\mathbf n$, where $\varepsilon$ is the axial strain and $\nu$ the Poisson ratio. Expanding to second order in the transverse magnetization and quantizing both the elliptical magnon mode and the Euler--Bernoulli mode gives~\cite{SM}
\begin{equation}
g_{mb} = \frac{(1+\nu)\gamma}{2M_s}\left(\frac{3\hbar^2}{\rho Y}\right)^{1/4}\frac{k_R\,\langle\tilde\phi''\rangle_{L_m}}{\sqrt{L_Rw_R}}\left|\frac{B_u}{\sqrt\epsilon} + B_v\sqrt\epsilon\right|
\label{eq:gmb}
\end{equation}
for a rectangular cross section, with $B_{u,v}$ the effective magnetoelastic constants for out-of-plane ($u$) and in-plane ($v$) precession. For a beam along [100], $B_u = B_v = B_1$. The magnetic volume cancels explicitly from Eq.~\eqref{eq:gmb}: the zero-point amplitude
squared scales as $1/V_m$, while the coupling integrates over $V_m$. The magnet geometry enters
only through the strain average $\langle\tilde\phi''\rangle_{L_m}$, which rises by at most
$\sim$45\% as $L_m \to 0$ at the clamp, and weakly through $\epsilon$. Shrinking the magnet
therefore gains moderate extra coupling, whereas $K$ grows as $1/V_m$ at fixed aspect ratio. 
A bow-tie cross section, that lowers the neutral axis, increases $g_{mb}$ by a further factor of 1.29 at the same $\omega_b$~\cite{SM}, giving $g_{mb}/2\pi = 35.6$~Hz for a beam along [100] and 39.6~Hz at the design point below.

%% ---------------------------------------------------------------- KERR-LIMITED COOPERATIVITY
\textit{Kerr-limited cooperativity.} Linearizing Eq.~\eqref{eq:H} about the driven steady state $\langle\hat m\rangle$ gives the enhanced coupling $G = g_{mb}\langle\hat m\rangle$. Eliminating the magnon and photon fluctuations dresses the mechanical susceptibility with the self-energy
\begin{equation}
\Sigma[\omega] = i|G|^2\big(\Xi[\omega] - \Xi^*[-\omega]\big),\,\ \Xi^{-1} = \chi_m^{-1} + g_{ma}^2\chi_a,
\label{eq:Sigma}
\end{equation}
where $\chi_j^{-1}[\omega] = \kappa_j + i(\Delta_j - \omega)$.

The mechanical frequency shifts by $\Delta\omega_b = -\Re\Sigma[\omega_b]$ (the magnon spring effect), and the mechanical linewidth increases by $\Gamma_{\rm mag} = 2\Im\Sigma[\omega_b]$. The cooperativity is $C = \Gamma_{\rm mag}/\Gamma_b = \Im\Sigma[\omega_b]/\kappa_b$, with $\Gamma_b = 2\kappa_b$.
The Kerr terms shift the magnon frequency by $2Kn_m + 3K_2n_m^2$. However, the linear response, on which Eq.~\eqref{eq:Sigma} rests, requires this shift to stay below $\kappa_m$, so $n_m \le n_{\rm th} \simeq \kappa_m/2|K|$. At the triple resonance~\cite{Zhang2016}, the drive sits on the lower polariton, $\omega_d = \omega_a - \omega_b/2$, and the anti-Stokes sideband sits on the upper polariton, whose magnon fraction is $1/2$ and whose half-width is $\kappa_+ = (\kappa_a+\kappa_m)/2$. Then $\Im\Sigma[\omega_b] \simeq |G|^2/(\kappa_a + \kappa_m)$, and
\begin{equation}
C \lesssim \frac{g_{mb}^2}{2|K|\kappa_b}\,\frac{\kappa_m}{\kappa_a + \kappa_m}.
\label{eq:Cbound}
\end{equation}
Equation~\eqref{eq:Cbound} is the central constraint on nanoscale magnomechanics. The maximum cooperativity is fixed by the ratio $g_{mb}^2/|K|$, not by the drive power. It is almost independent of $\kappa_m$ once $\kappa_m \gtrsim \kappa_a$. For our film with the field along [100] at 20~mK, $K/2\pi = +3.31$~Hz. Equation~\eqref{eq:Cbound} then gives $C = 0.26$, in agreement with the full calculation, reached at a drive of only 0.16~pW. The same nonlinearity that is negligible for a millimeter sphere~\cite{Wang2016} is the dominant limitation here.

%% ---------------------------------------------------------------- KERR CANCELLATION
\begin{figure}[t]
\centering
\includegraphics[width=0.9\linewidth]{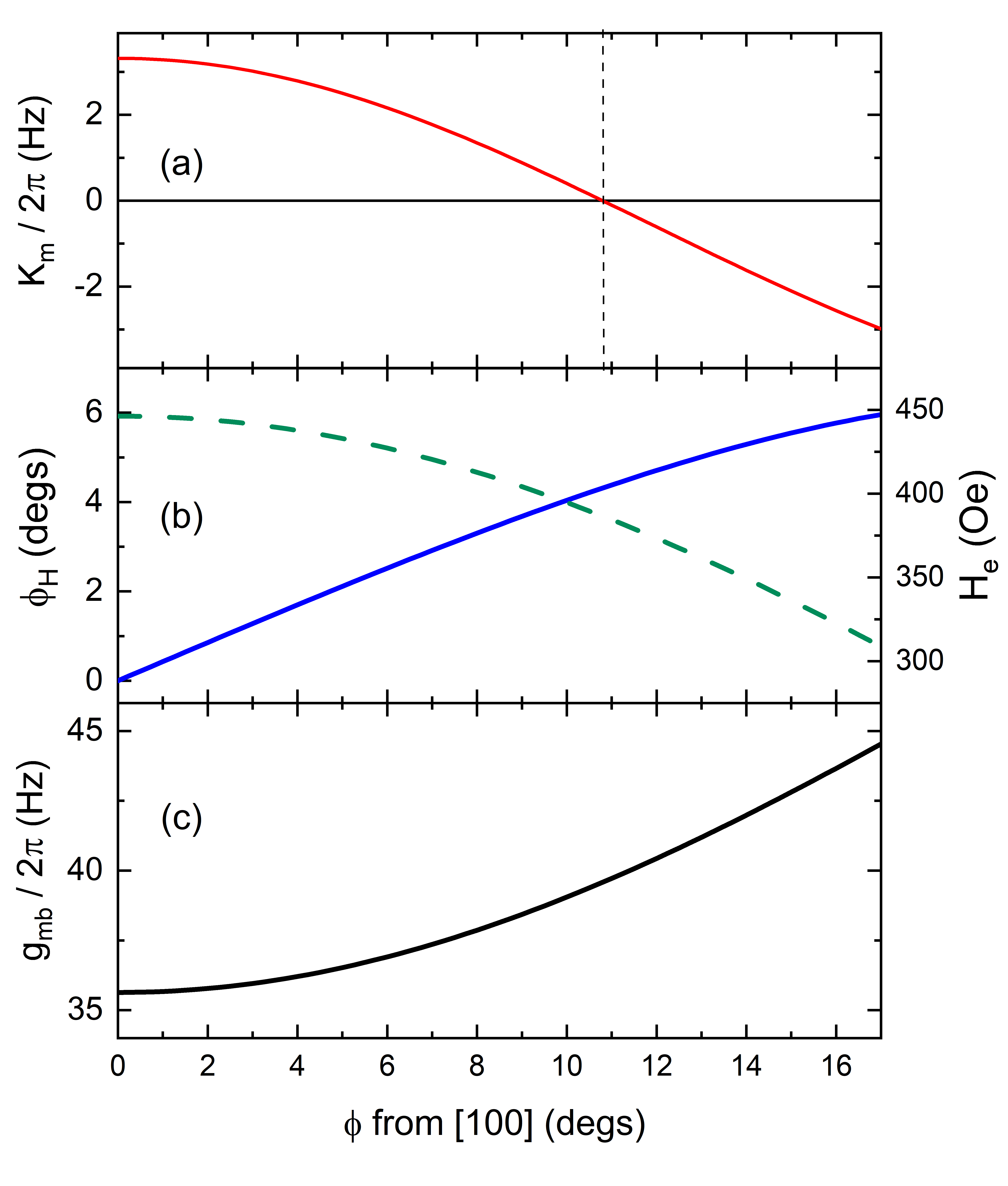}
\caption{Kerr cancellation by beam orientation (macrospin calculation, low-temperature constants; $\omega_m/2\pi = 2.60$~GHz and the static magnetization held along the beam at every angle). (a)~Kerr coefficient $K$ versus the beam angle $\phi$ from [100]. (b)~Field direction $\phi_H$ (solid) and magnitude $H_e$ (dashed) required by Eq.~\eqref{eq:cancel}. (c)~Magnon--phonon coupling for the asymmetric bow-tie cross section. The design point $\phi = 10.8^\circ$ is marked.}
\label{fig:kerr}
\end{figure}

\textit{Kerr cancellation.} Expanding the magnetic energy in the Holstein--Primakoff boson to quartic order gives two contributions to $K$~\cite{SM} via the shape and magnetocrystalline anisotropies. The shape anisotropy of the film, with factors $N_{x,y,z}$ for its normal, width and length, gives
\begin{equation}
K^{\rm sh} = -\frac{\omega_x}{16S}\left(1 + \frac{3}{\epsilon}\right) - \frac{\omega_y}{16S}\left(1 + 3\epsilon\right),
\label{eq:Ksh}
\end{equation}
where $\omega_{x,y} = 4\pi\gamma M_s(N_{x,y} - N_z)$, $\epsilon = (\omega_H + \omega_x)/(\omega_H + \omega_y)$, $\omega_H = \gamma H_{\rm eff}$
and $H_{\rm eff}$ is the static field along the magnetization, comprising the applied field ($H_e$) and the
cubic-anisotropy field [$H_{\rm eff} = H_e - 2|K_1|/M_s = 191$~Oe for $\mathbf M \parallel [100]$]. With the magnetization along the long axis of the element, where $N_x, N_y > N_z$, both terms are
negative: the demagnetizing stiffness falls as the precession cone opens. When the magnetization is perpendicular to the film plane, the sign of $K^{\rm sh}$ reverses,
as is familiar from the opposite nonlinear frequency shifts observed in FMR of in-plane and
perpendicularly magnetized films~\cite{Bunkov2023}. For the 650-nm-wide film, the in-plane term is as large as the out-of-plane one, and $K^{\rm sh}/2\pi = -1.07$~Hz. The cubic anisotropy of the (001) film, $K_1 = -2.5\times10^4$~erg\,cm$^{-3}$ at 20~mK, adds a contribution $K^{\rm c}$ whose sign follows the in-plane direction of the magnetization. It is positive along the hard in-plane axis [100] ($K^{\rm c}/2\pi = +4.39$~Hz) and negative along the in-plane easy axes $\langle110\rangle$. At room temperature ($K_1 = -6.1\times10^3$~erg\,cm$^{-3}$, $M_s = 140$~emu\,cm$^{-3}$) the two
terms partly cancel along [100] ($-0.97$ and $+1.41$~Hz, total $K/2\pi = +0.45$~Hz). On cooling to
20~mK, $|K_1|$ increases 4.1-fold; the cubic term grows to $+4.39$~Hz (partly offset by the larger
$M_s$), while the shape term barely changes, so $K/2\pi = +3.31$~Hz, 7.4 times its room-temperature value. All values are computed for the uniform (macrospin) mode with the effect on mode non-uniformity discussed later. 

The total $K$ therefore changes sign at an intermediate in-plane direction of the magnetization. Both the shape anisotropy and the magnetoelastic coupling refer to the beam axis, so we keep the magnetization along the beam and rotate the beam by $\phi$. The field direction that holds the magnetization there satisfies~\cite{SM}
\begin{equation}
H_eM_s\sin(\phi - \phi_H) = -\tfrac12K_1\sin4\phi,
\label{eq:cancel}
\end{equation}
independent of the shape anisotropy. Solving Eq.~\eqref{eq:cancel} together with $\omega_m(H_e,\phi_H) = 2\pi\times2.60$~GHz, we find that $K$ vanishes at $\phi = 10.8^\circ$, $\phi_H = 4.31^\circ$ and $H_e = 386.6$~Oe [Fig.~\ref{fig:kerr}(a)]. The cancellation is limited in practice by the field-angle stability ($\partial K/\partial\phi_H = 2\pi\times0.58$~Hz/deg). For $\delta\phi_H = \pm0.1^\circ$, together with the static magnetostrictive shift ($-0.28$~mHz), the effective Kerr coefficient is $K_{\rm eff}/2\pi = 0.058$~Hz, a 57-fold reduction. The next-order term, $|K_2|/2\pi = 2.1\times10^{-8}$~Hz, then contributes about 30\% of the nonlinear shift at threshold. Rotating the beam also brings in $B_2 = 2B_1$, which increases $g_{mb}$ by 11\% [Fig.~\ref{fig:kerr}(c)], so the figure of merit $g_{mb}^2/|K|$ of Eq.~\eqref{eq:Cbound} improves by a factor of about 70.

%% ---------------------------------------------------------------- BACKACTION
\begin{figure}[t]
\centering
\includegraphics[width=0.9\linewidth]{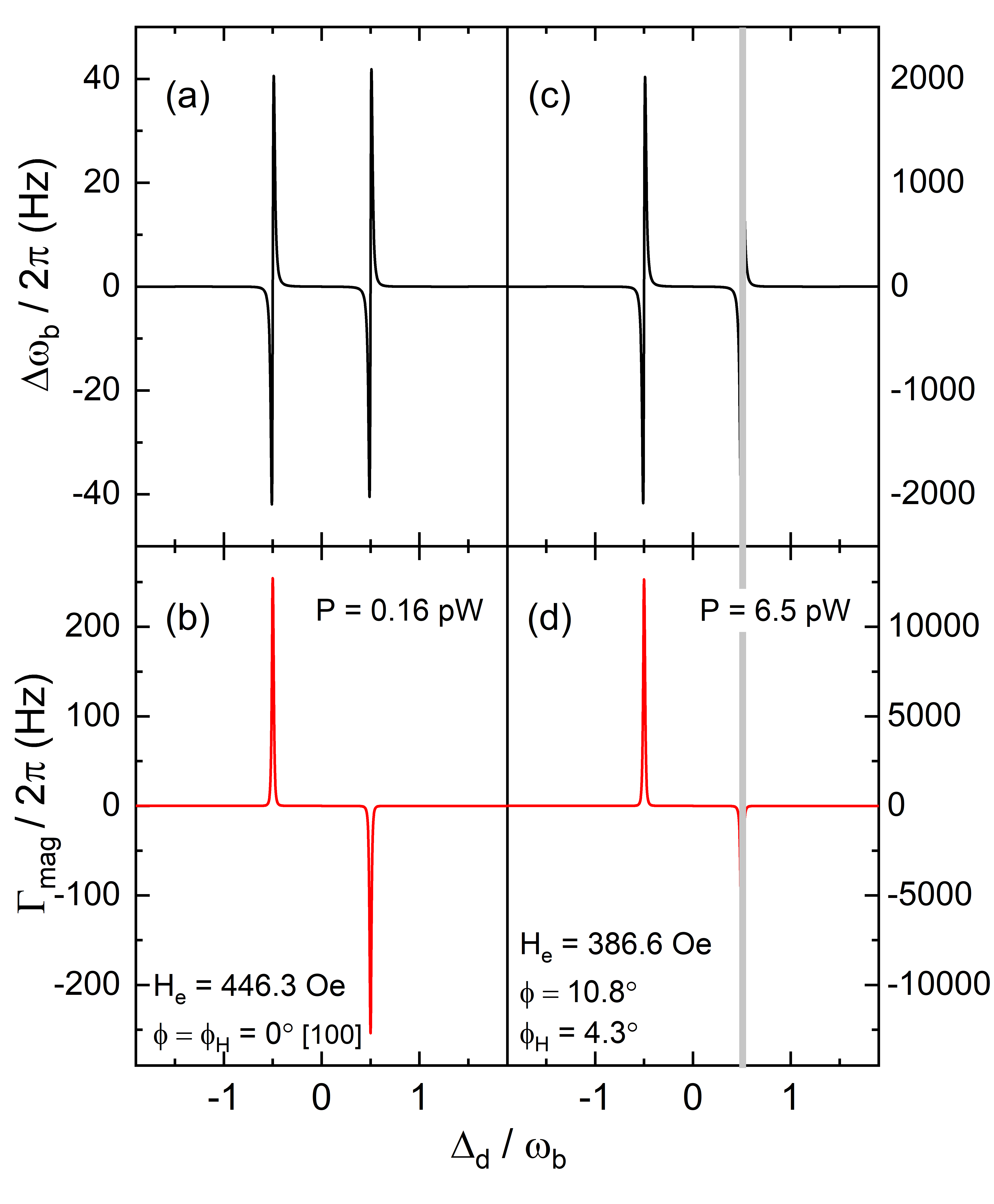}
\caption{Dynamical backaction at the Kerr threshold versus drive detuning $\Delta_d = \omega_d - \omega_a$. (a)~Magnon spring shift $\Delta\omega_b$ and (b)~magnomechanical damping $\Gamma_{\rm mag}$ for the beam along [100] ($H_e = 446.3$~Oe, $P = 0.16$~pW). (c),(d)~The same for the Kerr-cancelled design ($H_e = 386.6$~Oe, $P = 6.5$~pW). Note the 50-fold change of scale. Grey: parametrically unstable (self-oscillating) region~\cite{DeJesus1987}.}
\label{fig:backaction}
\end{figure}

\textit{Dynamical backaction.} Figure~\ref{fig:backaction} compares the backaction for the two orientations. Each is driven at its own linear-regime threshold, obtained from the steady-state magnon number including both Kerr terms~\cite{SM}. Along [100], the threshold at the triple resonance is 0.16~pW, giving a maximum spring shift of $\approx40$~Hz and $\Gamma_{\rm mag}/2\pi \approx 250$~Hz ($C = 0.25$). With the Kerr coefficient cancelled, the threshold rises to 6.5~pW ($n_m = 7.9\times10^5$, $G/2\pi = 35$~kHz). The spring shift then reaches $\approx2$~kHz and $\Gamma_{\rm mag}/2\pi \approx 12$~kHz, i.e. $C = 12.4$. Over the whole field sweep the steady state is unique, and all eigenvalues of the linearized drift matrix have negative real parts on the red-detuned side~\cite{SM,DeJesus1987}. The magnon number remains more than three orders of magnitude below $2S$, so the Holstein--Primakoff expansion holds~\cite{Li2018}. The same linearized model \cite{SM} predicts magnomechanically induced transparency in the probe reflection~\cite{Weis2010,Zhang2016}, a signature of coherent magnon - phonon interference in a magnetic volume $10^8$ times smaller than in Ref.~\cite{Zhang2016}. The coupling remains in the weak-coupling, high-cooperativity regime: $G < \kappa_m,\,(\kappa_a + \kappa_m)/2$.

%% ---------------------------------------------------------------- QUANTUM REGIME
\begin{figure}[h]
\centering
\includegraphics[width=0.9\linewidth]{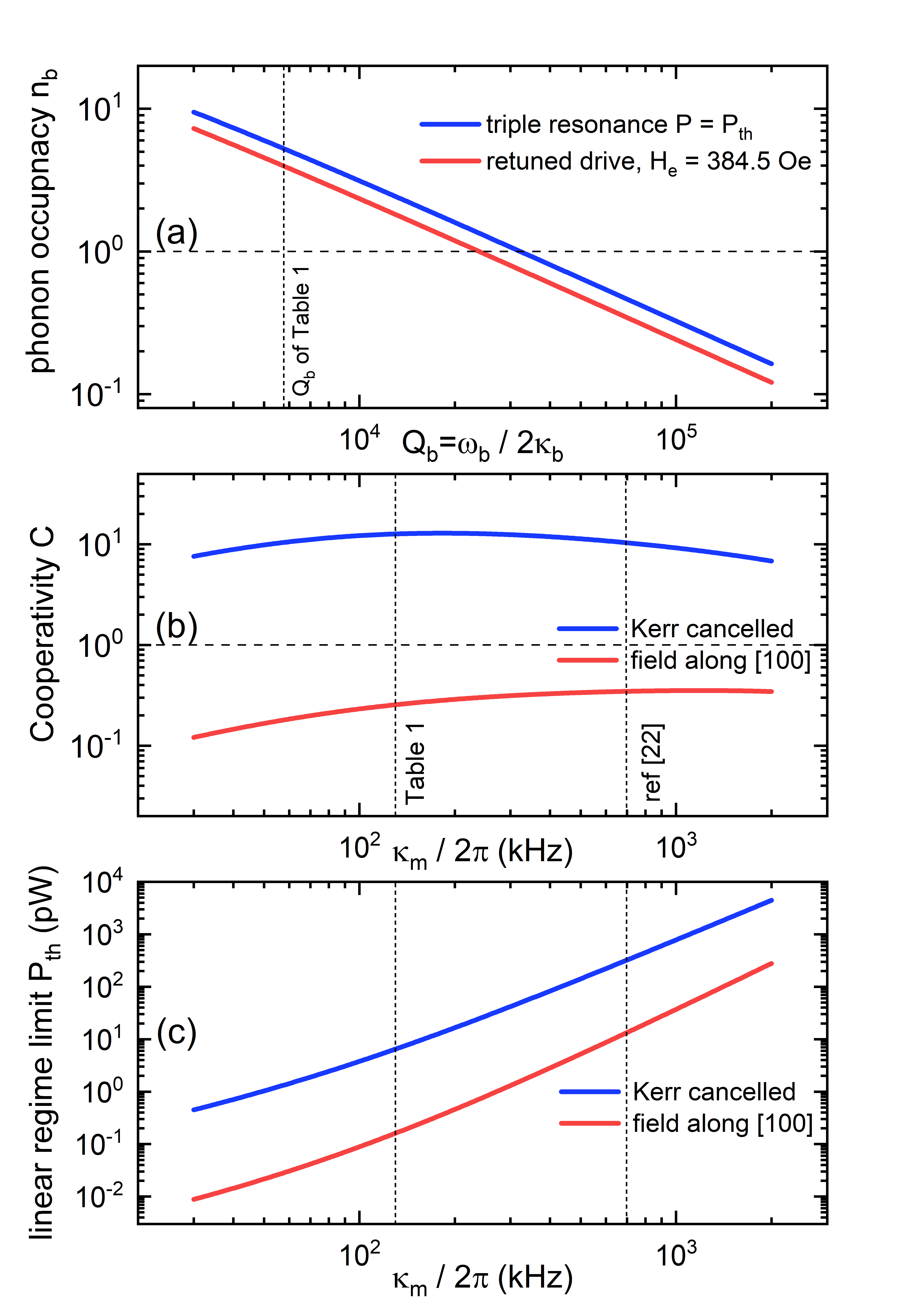}
\caption{Toward the quantum regime (Kerr-cancelled design, $T = 20$~mK). (a) Steady-state phonon occupancy, Eq.~\eqref{eq:nb}, for the macrospin mode, versus mechanical quality factor at the triple resonance with $P = P_{\rm th}$ (blue), and for the drive retuned one mechanical frequency below the lower polariton at $H_e = 384.5$~Oe (red; scaled from $C = 17.1$ at $Q_b = 5654$ using $C\propto1/\kappa_b$). The dashed line marks $n_b = 1$. (b) Cooperativity at the Kerr threshold and (c) the corresponding drive power versus the magnon
half-width, at the triple resonance with $Q_b = 5654$, for the Kerr-cancelled design (blue) and
the beam along [100] (red). Dotted lines: $\kappa_m$ of Table~\ref{tab:params}, and the half-width corresponding to the 1.4~MHz linewidth reported for YIG films at 20~mK~\cite{Kosen2019}.}
\label{fig:quantum}
\end{figure}

\textit{Toward the quantum regime.} Backaction damping couples the mechanical mode to the effectively zero-temperature magnon--photon bath. In the resolved-sideband limit, the steady-state occupancy is~\cite{WilsonRae2007,Marquardt2007}
\begin{equation}
n_b = \frac{n_b^{\rm th} + C\,n_{\min}}{1 + C},\qquad n_{\min} = \left(\frac{\kappa_+}{2\omega_b}\right)^2,
\label{eq:nb}
\end{equation}
where $n_b^{\rm th} = 73.2$ at 20~mK and $\kappa_+$ is the half-width of the cooling
polariton (the upper polariton at the triple resonance; for the retuned drive it is replaced
by the half-width $\kappa_-$ of the lower polariton~\cite{SM}). Here the quantum backaction limit of cooling, $n_{\min}\sim10^{-4}$, is negligible. In the macrospin approximation at the triple resonance, the Kerr-cancelled device reaches $C = 12.4$ and $n_b = 5.5$, compared with $n_b = 58$ along [100]. Retuning the drive to one mechanical frequency below the lower polariton moves the operating point to its magnon-like side, where the polariton linewidth approaches $\kappa_m$. This gives $C = 17.1$ and $n_b = 4.05$ at $H_e = 384.5$~Oe~\cite{SM}. Because this drive is
detuned by $\omega_b$ from the lower polariton, it produces $\sim10^4$ fewer magnons per watt
than the triple-resonance drive, so its linear-regime threshold is 139~nW rather than 6.5~pW;
the magnon number, which sets the Kerr limit, is comparable.
The magnon number at threshold is set by $K$ and $\kappa_m$ and does not depend on $\kappa_b$, so $C \propto Q_b$ at fixed Kerr limit. Ground-state occupancy, $n_b < 1$ (equivalently, a quantum cooperativity $C/n_b^{\rm th} > 1$), is therefore reached for $Q_b \gtrsim 2.4\times10^4$ with the retuned drive and $Q_b \gtrsim 3.3\times10^4$ at the triple resonance [Fig.~\ref{fig:quantum}(a)]. These values are four to six times above the $Q_b = 5.7\times10^3$ assumed in Table~\ref{tab:params}. Without the Kerr cancellation, ground-state cooling at the triple resonance would require $Q_b \gtrsim 1.6\times10^6$.

A known concern for YIG films is the enhanced magnon damping below $\sim$1~K. It arises from two-level fluctuators and from the inhomogeneous stray field of the paramagnetic GGG substrate, broadening the resonance about tenfold at millikelvin temperatures~\cite{Serha2024}. Equation~\eqref{eq:Cbound} shows why this is not problematic here. A larger $\kappa_m$ raises the Kerr-limited magnon number in proportion whilst broadening the cooling polariton by a similar factor. Figure~\ref{fig:quantum}(b) confirms that $C$ stays between 8 and 13 for $\kappa_m/2\pi$ from 50~kHz to 1.4~MHz. The cost is drive power: $P_{\rm th}$ rises from 6.5~pW to $\approx0.3$~nW at $\kappa_m/2\pi = 0.7$~MHz [Fig.~\ref{fig:quantum}(c)], which is still small compared with the cooling power of a dilution refrigerator. In the present geometry the stray field contribution is expected to be strongly reduced. With the field
applied close to the beam axis, the magnetized GGG cantilever carries surface magnetic charges
only on its end faces, so its stray field at the YIG is reduced. The bulk GGG chip at the clamp adds a largely
uniform offset because the film extends only 4~$\mu$m from a face hundreds of micrometres across, which is absorbed into the bias field, and its inhomogeneous part is confined
to within $\sim$0.5~$\mu$m of the clamp. Damping from two-level
fluctuators~\cite{Kosen2019} is unaffected by the geometry, and we therefore treat $\kappa_m$
as a free parameter in Fig.~\ref{fig:quantum}(b). Finally we return to the effect of a non-uniform mode profile on these numbers. Micromagnetic (OOMMF\cite{donahue1999oommf}) simulations of the
element give a mode profile partially pinned along the length and nearly flat across the width, for
which the quartic terms are enhanced by $\langle\psi^4\rangle \approx 1.5$ (cf.\ 2.25 for a fully
pinned mode)~\cite{SM}. 
Scaling $K$ and $K_2$ accordingly lowers the threshold magnon number by a factor of 0.64,
which reduces the cooperativity from 12.4 to 7.9 at the triple resonance and from 17.1 to 10.9
with the retuned drive ($n_b = 8.2$ and 6.2), and raises the $Q_b$ required for $n_b < 1$ to
$\approx 4\times10^4$, while shifting the cancellation angle by less than $1^\circ$~\cite{SM}.

%% ---------------------------------------------------------------- TABLE
\begin{table}[t]
\caption{Design parameters (Kerr-cancelled device, $T = 20$~mK). All decay rates are amplitude (half-width) rates.}
\label{tab:params}
\begin{ruledtabular}
\footnotesize\setlength{\tabcolsep}{2pt}
\begin{tabular}{lclc}
Parameter & Value & Parameter & Value \\ \hline
film ($\mu$m) & $4\times0.65\times0.04$ & $\omega_{a,m}/2\pi$ & 2.600~GHz \\
beam ($\mu$m) & $8\times0.65$ & $\omega_b/2\pi$ & 5.654~MHz \\
bow-tie (nm) & $92+277$ & $g_{ma}/2\pi$ & 2.83~MHz \\
$\phi$, $\phi_H$ & $10.8^\circ$, $4.31^\circ$ & $g_{mb}/2\pi$ & 39.6~Hz \\
$H_e$ & 386.6~Oe & $\kappa_a/2\pi$, $\kappa_{ex}/2\pi$ & 65, 25~kHz \\
$M_s$ (emu\,cm$^{-3}$) & 196 & $\kappa_m/2\pi$ & 130~kHz \\
$K_1$ (erg\,cm$^{-3}$) & $-2.5\times10^4$ & $\kappa_b/2\pi$ & 500~Hz \\
$K_{\rm eff}/2\pi$ & 0.058~Hz & $|K_2|/2\pi$ & $2.1\times10^{-8}$~Hz \\
\end{tabular}
\end{ruledtabular}
\end{table}

%% ---------------------------------------------------------------- OUTLOOK
\textit{Discussion.} Equation~\eqref{eq:Cbound} identifies $g_{mb}^2/(|K|\kappa_b)$ as the figure of merit for miniaturized magnomechanics. It points to three further levers. First, increasing the film thickness raises $C$ (sub-linearly, since $g_{mb}$ decreases weakly
through $\epsilon$ while $K$ falls more slowly than $1/V_m$ at fixed lateral size). Second, the residual $K_{\rm eff}$ is set by the field-angle stability, so finer angular control, or a second compensating anisotropy, would extend the linear regime further. Third, $C$ scales with the mechanical quality factor, which has yet to be established for GGG nanomechanical resonators at millikelvin temperatures. More broadly, the sign structure of the anisotropy-induced Kerr coefficient is generic to cubic ferrimagnets, so orientation-engineered Kerr cancellation should apply to any thin-film magnonic device in which nonlinearity limits the linear dynamic range, including magnon--qubit and magnon--photon transducers~\cite{Tabuchi2015,Hisatomi2016}.

In summary, we have shown that the magnon Kerr nonlinearity, scaling as $1/V_m$, is the fundamental limit on the cooperativity of nanoscale magnomechanics. Orienting the mechanical beam so that the shape and cubic-anisotropy contributions cancel removes this limit. The result is an on-chip magnomechanical device, $10^8$ times smaller in magnetic volume than existing implementations, with cooperativity of 8-11 at picowatt-to-nanowatt drive. It is robust to magnon damping,
and its phonon ground state is within reach for $Q_b \gtrsim 4\times10^4$.

%% ---------------------------------------------------------------- REFERENCES
%% (main text and Supplemental Material; generated by BibTeX with unsrt.bst and inlined for arXiv)

%% ================================================================
%% SUPPLEMENTAL MATERIAL
%% ================================================================
\clearpage
\onecolumngrid

%% S-numbered sections, equations, figures and tables
\setcounter{section}{0}
\setcounter{equation}{0}
\setcounter{figure}{0}
\setcounter{table}{0}
\renewcommand{\thesection}{S\arabic{section}}
\renewcommand{\thesubsection}{\thesection.\arabic{subsection}}
\renewcommand{\thesubsubsection}{\thesubsection.\arabic{subsubsection}}
\renewcommand{\theequation}{S\arabic{equation}}
\renewcommand{\thetable}{S\arabic{table}}
\renewcommand{\thefigure}{S\arabic{figure}}
%% unique hyperref anchors for the restarted counters
\renewcommand{\theHsection}{S\arabic{section}}
\renewcommand{\theHequation}{S\arabic{equation}}
\renewcommand{\theHtable}{S\arabic{table}}
\renewcommand{\theHfigure}{S\arabic{figure}}
\makeatletter
\renewcommand{\p@subsection}{}
\renewcommand{\p@subsubsection}{}
\renewcommand\section{\@startsection{section}{1}{\z@}{4.0ex plus 1ex minus .2ex}{2.0ex plus .2ex}{\normalfont\large\bfseries}}
\renewcommand\subsection{\@startsection{subsection}{2}{\z@}{3.0ex plus .8ex minus .2ex}{1.2ex plus .2ex}{\normalfont\normalsize\bfseries}}
\renewcommand\subsubsection{\@startsection{subsubsection}{3}{\z@}{2.0ex plus .5ex minus .2ex}{0.8ex plus .2ex}{\normalfont\normalsize\itshape}}
\makeatother
\setlength{\parskip}{4pt plus 1pt}
\renewcommand{\arraystretch}{1.2}
\setlength{\tabcolsep}{8pt}

\begin{center}
{\large\bfseries Supplemental Material: Kerr-Cancelled Magnomechanics at the Nanoscale}\\[8pt]
N. Gajurel, H. Brown, I. Wilson-Rae, and S. A. Cavill\\[2pt]
{\small\itshape School of Physics, Engineering and Technology, University of York, York, YO10 5DD, UK}
\end{center}
\vspace{6pt}

\noindent This Supplementary Material contains the derivations underlying the results of the main text. Section~\ref{S:sec:coupling}
derives the single magnon--phonon and magnon--photon coupling strengths of the proposed device. Section~\ref{S:sec:model} introduces
the Hamiltonian, the equations of motion and their linearisation, and Sec.~\ref{S:sec:probe} derives the probe reflection
spectrum. Section~\ref{S:sec:backaction} treats the dynamical backaction on the mechanical mode (magnon spring effect, magnomechanical
damping and cooperativity). The parameters are listed in Sec.~\ref{S:sec:params}, Sec.~\ref{S:sec:kerr} derives the magnon Kerr coefficient and shows how it is
cancelled by the orientation of the beam, and Sec.~\ref{S:sec:stability} establishes the stability conditions and the drive powers for
which the linear analysis is valid. All numbers refer to the Kerr-cancelled design of Table~\ref{S:tab:params} at $T_{\mathrm{bath}}=20$\,mK.

\section{Coupling strengths}\label{S:sec:coupling}

\subsection{Single magnon--phonon coupling strength}

\begin{figure}[h]
    \centering
    \includegraphics[width=0.5\linewidth]{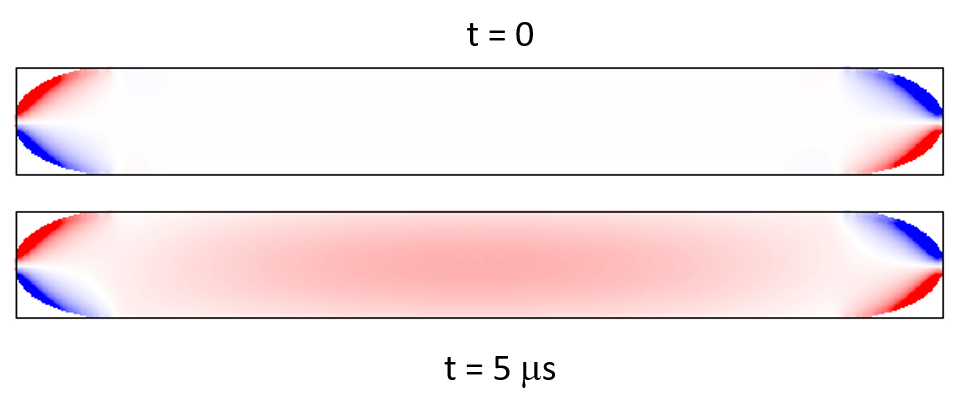}
    \caption{$M_y$ component (red +ve, blue -ve) of the magnetization in steady state ($t$= 0 s) and 5 $\mu$s after the application of a uniform RF $B_y$ field (quasi-steady state). $M_y$ is shown at a maximum of the periodic oscillation.}
    \label{S:fig:ooomf1}
\end{figure}

\begin{figure}[h]
    \centering
    \includegraphics[width=0.5\linewidth]{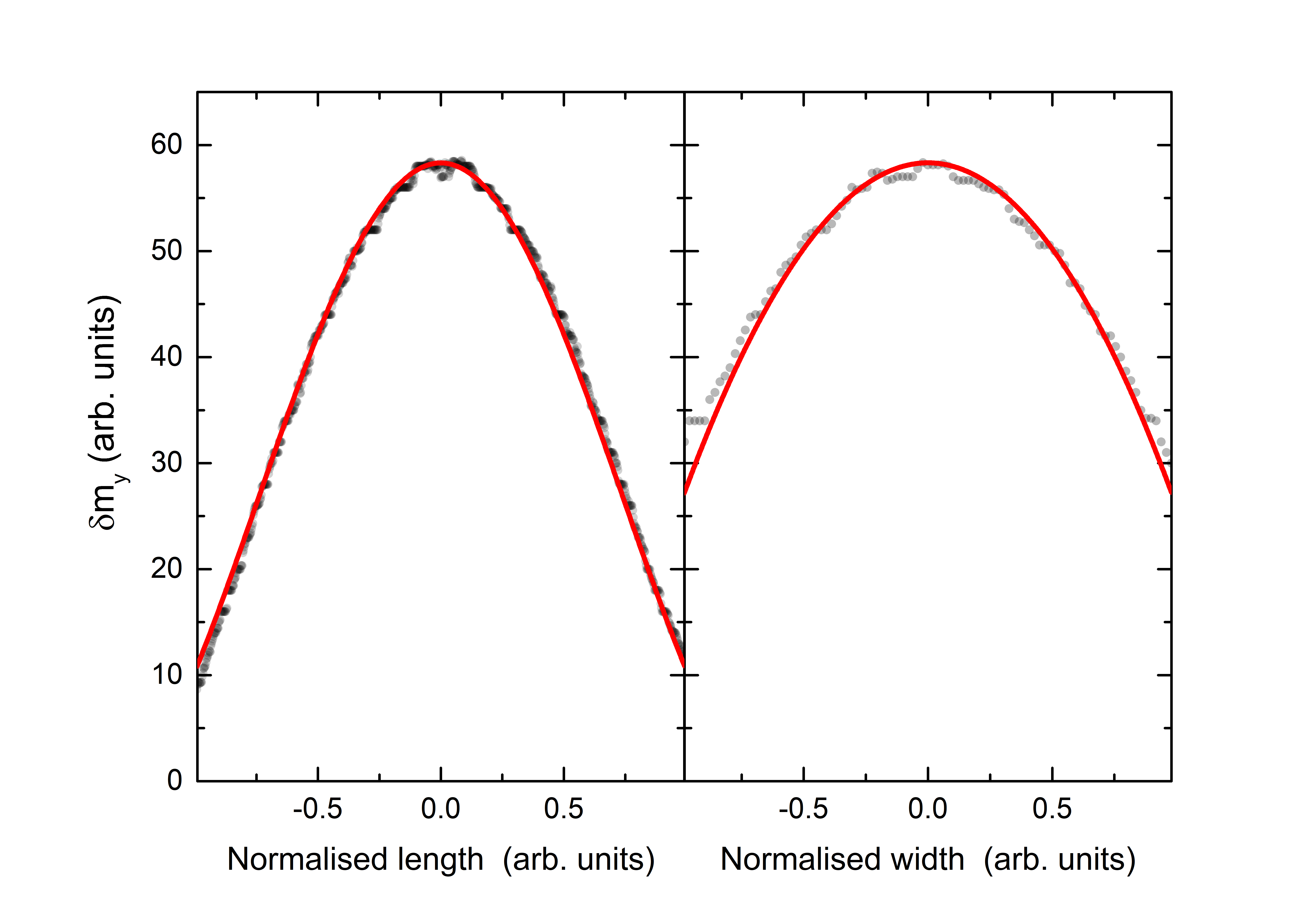}
    \caption{Mode profile obtained along the length and width of the magnetic structure. $\delta m_y$ is obtained from the difference between the two images in Fig.~\ref{S:fig:ooomf1}. Both profiles fit well to a \textcolor{black}{$\cos(kx_i)$} function (red curve) with uniform offset.}
    \label{S:fig:ooomf2}
\end{figure}

The fluctuations of the (unit) magnetisation of the fundamental Kittel-like mode are quantised in terms of the magnon
annihilation and creation operators $c_0$ and $c_0^\dagger$ as
\begin{align}
\delta m_x &= \sqrt{\frac{2\hbar\gam}{\Ms\Vm}}\,\Ell^{-\frac14}\big(c_0+c_0^\dagger\big)\cos\!\Big(\frac{\pi y}{\wm}\Big)\cos\!\Big(\frac{\pi z}{\Lm}\Big),\label{S:eq:dmx}\\
\delta m_y &= i\sqrt{\frac{2\hbar\gam}{\Ms\Vm}}\,\Ell^{\frac14}\big(c_0-c_0^\dagger\big)\cos\!\Big(\frac{\pi y}{\wm}\Big)\cos\!\Big(\frac{\pi z}{\Lm}\Big),\label{S:eq:dmy}\\
\delta m_z &\approx -\frac12\big(\delta m_x^2+\delta m_y^2\big),
\end{align}
where $\gam$ is the gyromagnetic ratio, $\Ms$ the saturation magnetisation, \textcolor{black}{$\Heff$ the static effective field along the magnetisation [applied field $\He$ plus the cubic-anisotropy field; $\Heff=\He-2|K_1|/\Ms$ for $\mathbf M\parallel[100]$],}
$\Vm=t_{\mathrm m}\wm\Lm$ the magnet volume, and the equilibrium magnetisation lies along $z$ with $x$ normal to the film. \textcolor{black}{Equations~\eqref{S:eq:dmx}--\eqref{S:eq:dmy} use the fully pinned profile $\cos(\pi y/\wm)\cos(\pi z/\Lm)$ for the derivation. Micromagnetic simulations (OOMMF~\cite{donahue1999oommf}, Figs.~\ref{S:fig:ooomf1} and~\ref{S:fig:ooomf2}) show that the actual mode is only partially pinned: close to pinned along the length and much flatter across the width. The numerical values below use the uniform (macrospin) mode (Sec.~\ref{S:sec:gmb_orient}); the simulated profile changes $g_{mb}$ by less than 1.5\% (Sec.~\ref{S:sec:Kcub}).}


In constructing the fluctuations of the magnetoelastic energy density, terms proportional to $c_0^2$ and
$c_0^{\dagger2}$ oscillate at $2\omega_m$ and therefore can be neglected via a secular approximation (or
time-averaging). Writing the bending strain of the beam (Euler--Bernoulli, axis along $z$) as
$u_{zz}=x\,x_{\mathrm{zpf}}\,\phi_n''(z)\,\bb$ and $u_{xx}=u_{yy}=-\nu u_{zz}$, with $\nu$ Poisson's ratio, $x$ the distance from
the neutral axis, $x_{\mathrm{zpf}}=\sqrt{\hbar/2\rho\omega_{\mathrm R}\AR\LR}$ the zero-point amplitude, $\rho$ the density,
$\AR$ and $\LR$ the cross-section and length of the resonator and $\phi_n(z)$ the mode shape normalised as
$\LR^{-1}\!\int\phi_n^2\,dz=1$, one finds to second order in the spin-wave operators
\begin{align}
\delta m_x^2u_{xx} &= -\frac{4\hbar\gam}{\Ms\Vm}\Ell^{-\frac12}\nu\,x\sqrt{\frac{\hbar}{2\rho\omega_{\mathrm R}}}\sqrt{\frac{1}{\AR\LR}}
\;\frac{d^2\phi_n(z)}{dz^2}\,\cd\,\bb\cos^2\!\Big(\frac{\pi y}{\wm}\Big)\cos^2\!\Big(\frac{\pi z}{\Lm}\Big),\\
\delta m_y^2u_{yy} &= -\frac{4\hbar\gam}{\Ms\Vm}\Ell^{\frac12}\nu\,x\sqrt{\frac{\hbar}{2\rho\omega_{\mathrm R}}}\sqrt{\frac{1}{\AR\LR}}
\;\frac{d^2\phi_n(z)}{dz^2}\,\cd\,\bb\cos^2\!\Big(\frac{\pi y}{\wm}\Big)\cos^2\!\Big(\frac{\pi z}{\Lm}\Big),\\
\delta\big(m_z^2\big)\,u_{zz} &= -\big(\delta m_x^2+\delta m_y^2\big)u_{zz} = \frac{1}{\nu}\big(\delta m_x^2u_{xx}+\delta m_y^2u_{yy}\big),
\end{align}
and hence the fluctuations of the magnetoelastic energy density are expressed as
\begin{multline}
\delta U_{\mathrm{me}} = -\frac{4B_1(\nu+1)\hbar\gam}{\Ms\Vm}\sqrt{\frac{\hbar}{2\rho\omega_{\mathrm R}}}\sqrt{\frac{1}{\AR\LR}}
\left[\Ell^{\frac12}+\Ell^{-\frac12}\right]\\
\times x\cos^2\!\Big(\frac{\pi y}{\wm}\Big)\cos^2\!\Big(\frac{\pi z}{\Lm}\Big)\frac{d^2\phi_n(z)}{dz^2}\,\cd\,\bb,
\end{multline}
where $B_1$ is the first magnetoelastic coupling constant.

Again, using the geometry of the proposed structure ($t_{\mathrm m}\ll\tR$), the strain may be considered uniform over the
thin film and hence evaluated at the interface, $x\to\tR/2$. Integrating over the magnet, it is found that
\begin{multline}
\int_{\Vm}\delta U_{\mathrm{me}}\,dV = -\frac{4B_1(\nu+1)\hbar\gam}{\Ms}\sqrt{\frac{\hbar}{2\rho\omega_{\mathrm R}}}\sqrt{\frac{1}{\AR\LR}}\,
\frac{\tR}{2}\left[\Ell^{\frac12}+\Ell^{-\frac12}\right]\\
\times\frac{1}{\Vm}\int_{\Vm}\cos^2\!\Big(\frac{\pi y}{\wm}\Big)\cos^2\!\Big(\frac{\pi z}{\Lm}\Big)\frac{d^2\phi_n(z)}{dz^2}\,dV\;\cd\,\bb.
\end{multline}
Shifting the origin of the magnetic coordinates such that it coincides with the elastic origin of the beam, the expression becomes
\begin{multline}
\int_{\Vm}\delta U_{\mathrm{me}}\,dV = -\frac{4B_1(\nu+1)\hbar\gam}{\Ms}\sqrt{\frac{\hbar}{2\rho\omega_{\mathrm R}}}\sqrt{\frac{1}{\AR\LR}}\,
\frac{\tR k^2}{2}\left[\Ell^{\frac12}+\Ell^{-\frac12}\right]\\
\times\Big\langle\sin^2\!\Big(\frac{\pi y}{\wm}\Big)\sin^2\!\Big(\frac{\pi z}{\Lm}\Big)\,\bar\phi_n''(z)\Big\rangle_{S_{\mathrm m}}\cd\,\bb,
\end{multline}
where $\bar\phi_n''(z)\equiv\phi_n''(z)/k^2$ is the dimensionless curvature, $k$ being the flexural wavenumber of mode $n$, and
$\langle\dots\rangle_{S_{\mathrm m}}$ denotes the spatial average of the enclosed function over the magnetic surface. By comparison
with the interaction Hamiltonian, $\hat H_{\mathrm{int}}=-\hbar g_0\,\cd\bb$, and using $\omega_{\mathrm R}=k^2\sqrt{EI/\rho\AR}$
($E$ Young's modulus, $I$ second moment of area), the single magnon--phonon coupling strength can be identified as
\begin{equation}\label{S:eq:g0}
g_0 = \frac{4B_1(\nu+1)\gam}{2\sqrt2\,\Ms}\sqrt{\frac{\hbar}{\LR}}\left(\frac{1}{EI\rho\AR}\right)^{\frac14}\tR k
\,{\color{black}\left[\Ell^{\frac12}+\Ell^{-\frac12}\right]}
\Big\langle\sin^2\!\Big(\frac{\pi y}{\wm}\Big)\sin^2\!\Big(\frac{\pi z}{\Lm}\Big)\bar\phi_n''(z)\Big\rangle_{S_{\mathrm m}}.
\end{equation}

\subsubsection{Arbitrary in-plane orientation of the beam and the magnetisation}\label{S:sec:gmb_orient}
The derivation above assumes that the beam, the bias field and the static magnetisation all lie along $[100]$, so that only $B_1$
enters. In the device the beam is cut at an angle \textcolor{black}{$\phi$} from $[100]$ in the (001) plane and the static magnetisation is held along
the beam (Sec.~\ref{S:sec:kerr}). The bending strain is then uniaxial along the beam direction $\mathbf n$,
$u_{ij}=\varepsilon\,[n_in_j-\nu(\delta_{ij}-n_in_j)]$, and the magnetoelastic energy density of the cubic crystal,
$B_1\sum_i\alpha_i^2u_{ii}+B_2\sum_{i\neq j}\alpha_i\alpha_ju_{ij}$, becomes, up to terms independent of $\boldsymbol\alpha$,
\begin{equation}
U_{\mathrm{me}}=(1+\nu)\,\varepsilon\Big[B_2(\boldsymbol\alpha\cdot\mathbf n)^2+(B_1-B_2)\sum_i\alpha_i^2n_i^2\Big],
\label{S:eq:Ume_n}
\end{equation}
with $\alpha_i$ the direction cosines of the magnetisation on the cubic axes. Expanding about the static direction in the two
transverse coordinates $(u,v)$ (out of plane and in plane), $U_{\mathrm{me}}\simeq\mathrm{const}-(1+\nu)\varepsilon(B_uu^2+B_vv^2)$
defines the effective constants $B_{u,v}=-\frac12\partial^2_{u,v}[U_{\mathrm{me}}/(1+\nu)\varepsilon]$. Quantising $u,v$ with the
elliptical magnon mode of the macrospin, whose stiffness ratio is \textcolor{black}{$\epsilon=A_{uu}/A_{vv}$} ($A$ the curvature matrix of the magnetic energy
about the static direction, $\omega_m=\sqrt{A_{uu}A_{vv}}$), gives for the uniform (macrospin) magnon mode
\begin{equation}
g_{mb}=\frac{(1+\nu)\gam}{2\Ms}\left(\frac{3\hbar^2}{\rho E}\right)^{\frac14}\frac{k\,\langle\bar\phi''\rangle_{\Lm}}{\sqrt{\LR w_{\mathrm R}}}
\left|\frac{B_u}{\textcolor{black}{\sqrt\epsilon}}+B_v\textcolor{black}{\sqrt\epsilon}\right|,\qquad
\langle\bar\phi''\rangle_{\Lm}=\frac{\sinh k\Lm+\sin k\Lm-\sigma(\cosh k\Lm-\cos k\Lm)}{k\Lm},
\label{S:eq:gmb_orient}
\end{equation}
for a rectangular cross-section. For \textcolor{black}{$\phi=0$} and a thin film, $B_u=B_v=B_1$ and \textcolor{black}{$\epsilon=1+4\pi\Ms/\Heff$}, and
Eq.~\eqref{S:eq:gmb_orient} reduces to Eq.~\eqref{S:eq:g0} for a rectangular beam with the uniform mode profile,
$\langle\sin^2(\pi y/\wm)\sin^2(\pi z/\Lm)\bar\phi''\rangle_{S_{\mathrm m}}\to\frac14\langle\bar\phi''\rangle_{\Lm}$. Since $B_2=2B_1$ for YIG, turning the
beam away from $[100]$ increases $B_{u,v}$ and hence $g_{mb}$ [Fig.~\ref{S:fig:kerrcancel}(c)]. The static direction, $\epsilon$ and $B_{u,v}$
are obtained from the full macrospin energy of Sec.~\ref{S:sec:kerr} (Zeeman, demagnetisation of the rectangular film and cubic
anisotropy).

\subsubsection{Numerical evaluation of the magnon--phonon coupling}
For a rectangular cross-section, $\AR=w_{\mathrm R}\tR$ and $I=w_{\mathrm R}\tR^3/12$, the beam thickness drops out of $g_{mb}$
and enters only the mechanical frequency,
\begin{equation}
\omega_b=k^2\tR\sqrt{\frac{E}{12\rho}},\qquad k=\frac{\lambda_1}{\LR},\quad\lambda_1=1.8751,
\label{S:eq:wb_num}
\end{equation}
so that $\tR$ sets $\omega_b$ independently of $g_{mb}$. For the fundamental mode of the cantilever, clamped at $z=0$, the mode
shape normalised as $\LR^{-1}\int_0^{\LR}\phi^2dz=1$ and its dimensionless curvature are
\begin{equation}
\begin{gathered}
\phi(z)=\cosh kz-\cos kz-\sigma(\sinh kz-\sin kz),\qquad
\bar\phi''(z)=\cosh kz+\cos kz-\sigma(\sinh kz+\sin kz),\\
\sigma=\frac{\cosh\lambda_1+\cos\lambda_1}{\sinh\lambda_1+\sin\lambda_1}=0.7341,
\end{gathered}
\end{equation}
with $\bar\phi''(0)=2$ at the clamp. The film covers the full width of the beam ($\wm=w_{\mathrm R}$) and extends from the clamp to
$z=\Lm$. We use the constants of Table~\ref{S:tab:gmbconst} (Gaussian units).

\begin{table}[H]
\centering
\caption{Material constants used in the evaluation of $g_{mb}$ (YIG film at $T_{\mathrm{bath}}=20$\,mK on a GGG cantilever).}\label{S:tab:gmbconst}
\begin{tabular}{lcc}
\toprule
Quantity & Value & Unit\\
\midrule
Magnetoelastic constants of YIG, $B_1$, $B_2$ & $3.48\times10^{6}$, $6.96\times10^{6}$ & erg\,cm$^{-3}$\\
Poisson ratio, $\nu$ (GGG $\simeq$ YIG) & 0.28 & --\\
Density of GGG, $\rho$ & 7.08 & g\,cm$^{-3}$\\
Young's modulus of GGG, $E$ & $2.22\times10^{12}$ & dyn\,cm$^{-2}$\\
$\Ms$, $K_1$ (20\,mK) & 196, $-2.5\times10^{4}$ & emu\,cm$^{-3}$, erg\,cm$^{-3}$\\
$\gam$ & $1.76\times10^7$ & rad\,s$^{-1}$\,Oe$^{-1}$\\
\bottomrule
\end{tabular}
\end{table}

\begin{figure}[h]
    \centering
    \includegraphics[width=0.5\linewidth]{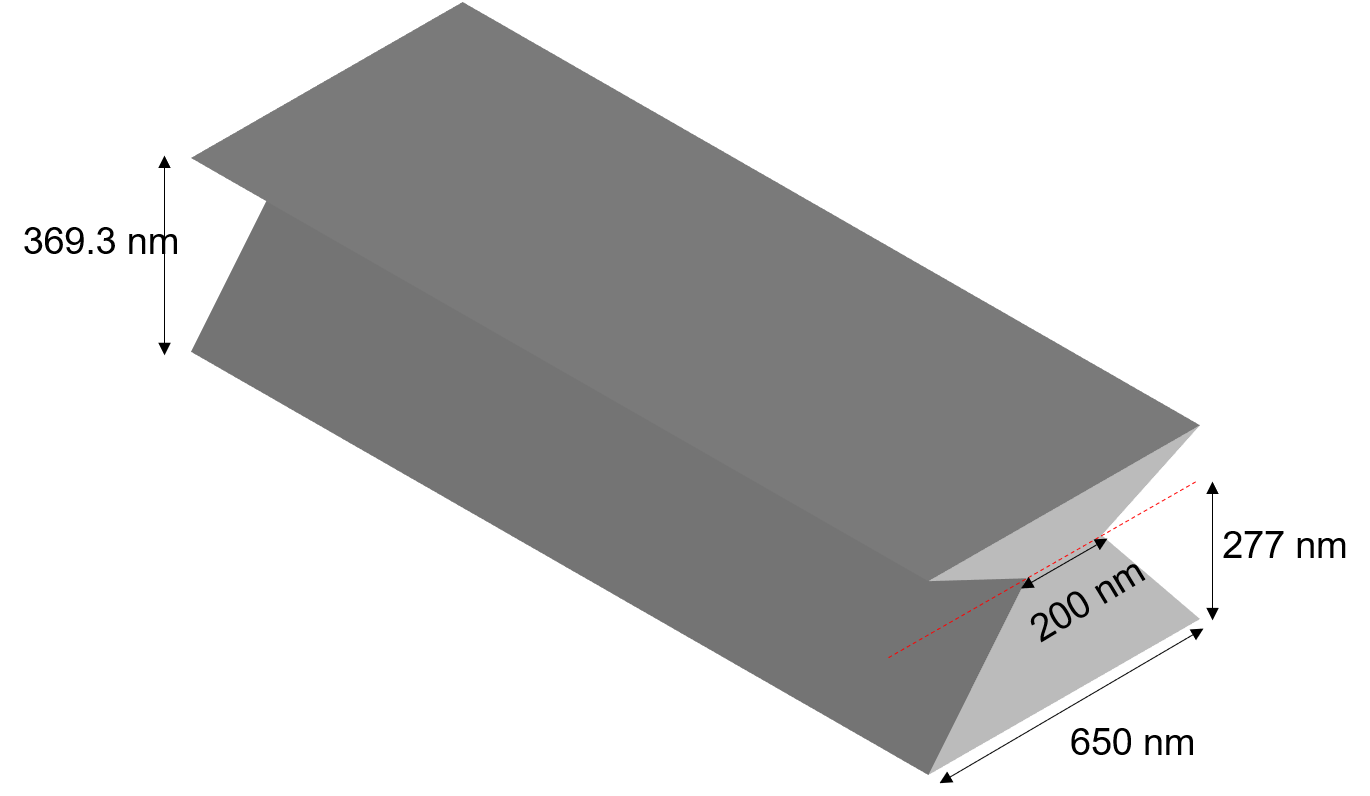}
    \caption{Asymmetric bow-tie cross section.}
    \label{S:fig:bow_tie}
\end{figure}

We first evaluate a rectangular reference beam of the same length and width, $\LR\times w_{\mathrm R}\times\tR=8\,\mu\mathrm m\times650\,\mathrm{nm}\times400$\,nm,
which has the same $\omega_b$ as the bow-tie cantilever of the device (below);
$k=2.344\times10^{3}$\,cm$^{-1}$ and Eq.~\eqref{S:eq:wb_num} gives $\omega_b/2\pi=5.654$\,MHz, with $k\tR=0.094\ll1$ and
$t_{\mathrm m}/\tR=0.10$. The film is $\Lm\times\wm\times t_{\mathrm m}=4\,\mu\mathrm m\times650\,\mathrm{nm}\times40$\,nm, so
$k\Lm=0.938$ and $\langle\bar\phi''\rangle_{\Lm}=1.323$. The beam factors are
\begin{equation}
\left(\frac{3\hbar^2}{\rho E}\right)^{\frac14}=2.146\times10^{-17}\,\mathrm{cm}^2,\qquad
\frac{k}{\sqrt{\LR w_{\mathrm R}}}=1.028\times10^{7}\,\mathrm{cm}^{-2},\qquad
\frac{(1+\nu)\gam}{2\Ms}=5.747\times10^{4}\,\mathrm{s^{-1}\,(erg\,cm^{-3})^{-1}} .
\end{equation}
At the Kerr-cancelled design point (beam at \textcolor{black}{$\phi=10.8^\circ$}, field at $\phi_H=4.31^\circ$ from $[100]$, $\He=386.6$\,Oe, static
magnetisation along the beam, $\omega_m/2\pi=2.600$\,GHz; Sec.~\ref{S:sec:kerr}) the macrospin model gives \textcolor{black}{$\epsilon=6.40$},
$B_u=3.716\times10^{6}$ and $B_v=3.951\times10^{6}$\,erg\,cm$^{-3}$, so \textcolor{black}{$|B_u/\sqrt\epsilon+B_v\sqrt\epsilon|$}$=1.147\times10^{7}$\,erg\,cm$^{-3}$ and
\begin{equation}
g_{mb}=\big(5.747\times10^{4}\big)\big(2.146\times10^{-17}\big)\big(1.028\times10^{7}\big)(1.323)\big(1.147\times10^{7}\big)\,\mathrm s^{-1}
=192\textcolor{black}{\,\mathrm{rad}}\,\mathrm s^{-1},\qquad g_{mb}/2\pi=30.6\,\mathrm{Hz},
\end{equation}
for a rectangular cross-section. For comparison, with beam, field and magnetisation along $[100]$
($\He=446$\,Oe at the same $\omega_m$, $B_u=B_v=B_1$, \textcolor{black}{$\epsilon=6.65$}) the same rectangular beam gives $g_{mb}/2\pi=27.6$\,Hz. The zero-point
amplitude is $x_{\mathrm{zpf}}=\sqrt{\hbar/2\rho\omega_b\AR\LR}=1.00\times10^{-14}$\,m.  Under the EB approximation $g_{mb}$ can be further enhanced by utilizing an asymmetric bow tie cross section as shown in Fig.~\ref{S:fig:bow_tie}, which moves the neutral axis downwards, enabling a larger strain at the film-resonator interface. For a general cross-section the zero-point strain at the film is
$\varepsilon_{\mathrm{zpf}}=c_{\mathrm{top}}\,\phi''(z)\,x_{\mathrm{zpf}}$, with $c_{\mathrm{top}}$ the distance from the neutral axis to the film,
$x_{\mathrm{zpf}}=\sqrt{\hbar/2\rho\AR\LR\omega_b}$ and $\omega_b=k^2\sqrt{EI_x/\rho\AR}$, so that at fixed $\LR$
\begin{equation}
g_{mb}\propto c_{\mathrm{top}}\,(\AR I_x)^{-\frac14}.
\label{S:eq:gmb_shape}
\end{equation}
For the rectangle, $c_{\mathrm{top}}=\tR/2$, $\AR=w_{\mathrm R}\tR$ and $I_x=w_{\mathrm R}\tR^3/12$, this factor is $12^{1/4}/(2\sqrt{w_{\mathrm R}})$ and
$\tR$ drops out, as stated above. The bow-tie has no single thickness, but the same scaling holds: multiplying all heights of the
cross-section by a common factor $s$ at fixed widths multiplies $c_{\mathrm{top}}$ by $s$, $\AR$ by $s$ and $I_x$ by $s^3$, so
$c_{\mathrm{top}}(\AR I_x)^{-1/4}$ is unchanged while $\omega_b$ is multiplied by $s$. The total height of the bow-tie therefore sets
$\omega_b$ only, and $g_{mb}$ depends only on the shape of the cross-section (neck width and the ratios of the heights and widths of
the two sections). For the cross-section of Fig.~\ref{S:fig:bow_tie} (650\,nm top and bottom faces, 200\,nm neck, bottom section three times taller
than the top one) $c_{\mathrm{top}}(\AR I_x)^{-1/4}$ is 1.29 times that of the rectangle; $\omega_b/2\pi=5.654$\,MHz is obtained with
section heights of 92.3 and 277\,nm (369.3\,nm in total), with the neutral axis 201\,nm below the film. Since $B_{u,v}$ and \textcolor{black}{$\epsilon$} are
unchanged, $g_{mb}/2\pi=1.29\times30.6=39.6$\,Hz at the Kerr-cancelled design point, and $1.29\times27.6=35.6$\,Hz along $[100]$.
The device uses this bow-tie cross-section, and $g_{mb}/2\pi=39.6$\,Hz is the value used throughout (Table~\ref{S:tab:params}).

In the following sections the magnon operator $c_0$ is denoted $\hat m$, the mechanical frequency $\omega_{\mathrm R}$ is denoted
$\omega_b$, and $g_{mb}\equiv g_0$.

\subsection{Magnon--photon coupling strength}\label{S:sec:gma}

In the proposed device a superconducting low-impedance lumped-element LC resonator~\cite{Hou2019} is flip-chip mounted face-down
above the cantilever, at a gap $d_c$ from the YIG film, with its inductor wire running along the beam ($z$) directly above
the film (see the device schematic in the main text). The magnon--photon coupling originates from the Zeeman interaction between
the microwave field of the inductor and the magnetisation of the film. In this section SI units are used:
$\Ms=196$\,emu\,cm$^{-3}$ corresponds to $1.96\times10^5$\,A\,m$^{-1}$, and $\gamma=10^4\gam=1.76\times10^{11}$\,rad\,s$^{-1}$\,T$^{-1}$.
The interaction Hamiltonian is
\begin{equation}
\hat H_{\mathrm{int}}=-\int_{\Vm}\hat{\mathbf M}(\mathbf r)\cdot\hat{\mathbf B}_c(\mathbf r)\,\mathrm d^3\mathbf r .
\label{S:eq:mp_zeeman}
\end{equation}

\subsubsection{Resonator field}
Retaining the fundamental mode of the LC resonator, of frequency $\omega_a=1/\sqrt{LC}$ and characteristic impedance
$Z_r=\sqrt{L/C}$, the inductor current is $\hat I=I_{\mathrm{zpf}}(\hat a+\hat a^\dagger)$. In the vacuum state the magnetic energy is
half of the zero-point energy, $\frac12LI_{\mathrm{zpf}}^2=\frac14\hbar\omega_a$, so that
\begin{equation}
I_{\mathrm{zpf}}=\sqrt{\frac{\hbar\omega_a}{2L}}=\omega_a\sqrt{\frac{\hbar}{2Z_r}} .
\label{S:eq:mp_izpf}
\end{equation}
The field at the film is $\hat{\mathbf B}_c(\mathbf r)=\mathbf b_{\mathrm{rf}}(\mathbf r)\hat I$, with $\mathbf b_{\mathrm{rf}}$ the field per
unit current~\cite{Hou2019}; we write $\hat{\mathbf B}_c=B_{\mathrm{zpf}}\,\mathbf b(\mathbf r)(\hat a+\hat a^\dagger)$, with
$B_{\mathrm{zpf}}=|\bar{\mathbf b}_{\mathrm{rf}}|I_{\mathrm{zpf}}$ the zero-point field averaged over the film and $\mathbf b$ its
dimensionless profile. At fixed $\omega_a$ the coupling therefore grows as $Z_r^{-1/2}$ (larger zero-point current) and as the
field per unit current (narrow wire, small gap). A half-wavelength coplanar-waveguide (CPW) resonator has an effective impedance
at the current antinode $Z_{\mathrm{eff}}=\omega_aL_{\mathrm{eff}}\approx78\,\Omega$ ($Z_0=50\,\Omega$, $\epsilon_{\mathrm{eff}}=6.45$,
$L_{\mathrm{eff}}=4.80$\,nH at 2.60\,GHz), whereas the interdigitated lumped-element resonator of Ref.~\cite{Hou2019} has
$Z_r\approx15.3\,\Omega$. At the same frequency the lumped element thus has a zero-point current larger by
$\sqrt{78/15.3}=2.26$.

\subsubsection{Magnetisation}
The magnetisation is related to the total spin by $\hat{\mathbf M}=-\gamma\hat{\mathbf S}/\Vm$, with total spin
$S=\Ms\Vm/\gamma\hbar$. In the low-excitation regime $\langle\hat m^\dagger\hat m\rangle\ll2S$ the Holstein--Primakoff
transformation gives $\hat S_+\simeq\hbar\sqrt{2S}\,\hat m$ and $\hat S_-\simeq\hbar\sqrt{2S}\,\hat m^\dagger$. Including the
ellipticity of the precession \textcolor{black}{(Sec.~\ref{S:sec:Ksh}),} the out-of-plane ($x$) and in-plane transverse ($y$) components read
\begin{equation}
\hat M_x=\frac{\gamma\hbar}{\Vm}\sqrt{\frac S2}\,\epsilon^{-\frac14}\big(\hat m+\hat m^\dagger\big)\psi(\mathbf r),\qquad
\hat M_y=i\frac{\gamma\hbar}{\Vm}\sqrt{\frac S2}\,\epsilon^{\frac14}\big(\hat m-\hat m^\dagger\big)\psi(\mathbf r),
\label{S:eq:mp_M}
\end{equation}
where $\epsilon=A_{xx}/A_{yy}$ is the ratio of the out-of-plane and in-plane stiffnesses of the macrospin about its static direction
(\textcolor{black}{$\epsilon=1+4\pi\Ms/\Heff$} for a thin film along $[100]$, Eqs.~\eqref{S:eq:dmx}--\eqref{S:eq:dmy}), and $\psi(\mathbf r)$ is the mode
profile normalised to $\langle\psi^2\rangle_{\Vm}=1$. Consistent with the macrospin treatment of the Kerr coefficient
(Sec.~\ref{S:sec:kerr}) we use the uniform mode, $\psi=1$. At the design point the macrospin model gives $\epsilon=6.40$
and $\epsilon^{1/4}=1.59$.

\subsubsection{Coupling}
The inductor wire runs along the static magnetisation, so beneath it the microwave field is parallel to the film and transverse
to the beam, $\hat{\mathbf B}_c\parallel\hat{\mathbf y}$, which is the orientation that drives the Kittel mode. Substituting
Eq.~\eqref{S:eq:mp_M} into Eq.~\eqref{S:eq:mp_zeeman}, absorbing the phase into the magnon operator ($\hat m\to i\hat m$) and
neglecting the counter-rotating terms $\hat a\hat m$ and $\hat a^\dagger\hat m^\dagger$, which oscillate at
$\omega_a+\omega_m\simeq2\omega_a$ (rotating-wave approximation), yields $\hat H_{\mathrm{int}}\simeq\hbar g_{ma}(\hat a\hat m^\dagger+\hat a^\dagger\hat m)$ with
\begin{equation}
g_{ma}=\epsilon^{\frac14}\,\eta\,\gamma B_{\mathrm{zpf}}\sqrt{\frac S2},\qquad
\eta=\frac{1}{\Vm}\int_{\Vm}b_y(\mathbf r)\psi(\mathbf r)\,d^3\mathbf r ,
\label{S:eq:gma_B}
\end{equation}
with $\eta=1$ for the uniform mode and $B_{\mathrm{zpf}}$ defined as the film average. Equivalently $g_{ma}=g_s\sqrt{2S}$ with the
single-spin coupling $g_s=\frac12\epsilon^{1/4}\gamma\,b_{\mathrm{rf}}\,\omega_a\sqrt{\hbar/2Z_r}$, which is the result of
Ref.~\cite{Hou2019}, $g_s=g_e\mu_Bb_{\mathrm{rf}}\omega_a/\sqrt{8\hbar Z_r}$, multiplied by the ellipticity factor $\epsilon^{1/4}$ of the
in-plane-driven thin-film mode. 

\subsubsection{Lumped-element resonator for the device}
For the film of Table~\ref{S:tab:params} ($\Vm=1.04\times10^{-19}$\,m$^3$)
\begin{equation}
\begin{gathered}
S=\frac{\Ms\Vm}{\gamma\hbar}=1.10\times10^{9},\qquad\sqrt{S/2}=2.343\times10^{4},\\
g_{ma}=(1.59)\big(1.76\times10^{11}\big)\big(2.343\times10^{4}\big)B_{\mathrm{zpf}}=6.56\times10^{15}\,\mathrm{s^{-1}\,T^{-1}}\times B_{\mathrm{zpf}},
\end{gathered}
\end{equation}
so the design value $g_{ma}=\omega_b/2=2\pi\times2.827$\,MHz requires $B_{\mathrm{zpf}}=2.71$\,nT.

We take the low-impedance lumped-element resonator of Ref.~\cite{Hou2019}, $Z_r=15.3\,\Omega$, scaled to
$\omega_a/2\pi=2.600$\,GHz, i.e.\ $L=Z_r/\omega_a=0.94$\,nH and $C=1/Z_r\omega_a=4.0$\,pF. Equation~\eqref{S:eq:mp_izpf} gives
$I_{\mathrm{zpf}}=30.3$\,nA, compared with 13.4\,nA for the CPW.

The magnon mode should be driven by a field that is in plane ($B_y$), homogeneous over the film and without a normal component
($B_x$). We therefore use a wide inductor strip, $W\gg\wm$, centred above the film at a gap $d<W/2$, with the ground plane of the
resonator chip on the far side of the substrate, as in a microstrip. The return current then flows in the ground plane rather than in
coplanar conductors next to the strip, so the large $B_x$ peaks over the gaps of a CPW are absent. For a thin strip of uniform
current density the fields in the film plane, at lateral position $y$ from the centre of the strip, are
\begin{equation}
B_y(y)=\frac{\mu_0I_{\mathrm{zpf}}}{2\pi W}\left[\arctan\frac{W/2-y}{d}+\arctan\frac{W/2+y}{d}\right],\qquad
B_x(y)=\frac{\mu_0I_{\mathrm{zpf}}}{4\pi W}\ln\frac{(W/2+y)^2+d^2}{(W/2-y)^2+d^2},
\label{S:eq:Bstrip}
\end{equation}
and the ground plane at a distance $h$ adds an image strip carrying $-I_{\mathrm{zpf}}$ at $d+2h$. For $d\ll W$, $B_y$ tends to
the current-sheet value $\mu_0I_{\mathrm{zpf}}/2W$. We average $B_y$ over the film width, $|y|\le\wm/2$, to obtain $B_{\mathrm{zpf}}$.
$B_x$ vanishes at the centre and is odd in $y$, so it does not couple to the uniform mode; its largest value, at the film edges, is
set by $\wm/W$ and is about 10\% of $B_y$ for $W=4\,\mu$m, almost independent of $d$, for $d < W/2$.

Table~\ref{S:tab:gma} gives the coupling for $W=2$ and $4\,\mu$m. For $W=4\,\mu$m, $2g_{ma}=\omega_b$ is reached at
$d_c=1.60\,\mu$m ($d_c/W=0.40$), where $B_y$ varies by 0.9\% over the film. For $W=2\,\mu$m the coupling is larger,
$g_{ma}/2\pi=4.9$\,MHz at $d_c=W/2=1\,\mu$m, and $2g_{ma}=\omega_b$ would be reached only at $d=2.08\,\mu$m ($d/W=1.04$),
outside the uniform-field regime; at $d_c=1\,\mu$m the design value is instead obtained by raising the impedance. We define $Z_r^*$ as the resonator impedance
that gives $2g_{ma}=\omega_b$ at a given gap; since $g_{ma}\propto Z_r^{-1/2}$ at fixed $\omega_a$ and field per unit current,
\begin{equation}
Z_r^*=Z_r\left(\frac{2g_{ma}}{\omega_b}\right)^2,\qquad Z_r=15.3\,\Omega,
\label{S:eq:Zrstar}
\end{equation}
with $g_{ma}$ the coupling at that gap for $Z_r=15.3\,\Omega$ (last column of Table~\ref{S:tab:gma}); at $d=1\,\mu$m and $W=2\,\mu$m,
$Z_r^*\approx46\,\Omega$. The single-spin coupling at the design point,
$g_s/2\pi=60$\,Hz, is well below the 263\,Hz measured in Ref.~\cite{Hou2019}, so the required coupling is within reach.
A ground plane close to the strip reduces the field at the film: for $W=4\,\mu$m and $d=W/2$, by 21\%, 12\% and 5\% for $h=5$, 10
and $25\,\mu$m, which is compensated by a slightly smaller $d$.  We take a cavity linewidth
$\kappa_a/2\pi=65$\,kHz (Table~\ref{S:tab:params}), i.e.\ an internal loss rate $\kappa_i=\kappa_a-\kex=2\pi\times40$\,kHz and a loaded quality
factor $\omega_a/2\kappa_a=2.0\times10^4$ for the superconducting lumped-element resonator.
The values of Table~\ref{S:tab:gma} are estimates, and in practice
$2g_{ma}=\omega_b$ is set by adjusting $d$.
\begin{table}[H]
\centering
\caption{Magnon--photon coupling versus the gap $d$ between the YIG film and an inductor strip of width $W=2$ and $4\,\mu$m
($Z_r=15.3\,\Omega$, $I_{\mathrm{zpf}}=30.3$\,nA, $\omega_a/2\pi=2.600$\,GHz, $\epsilon^{1/4}=1.59$, uniform mode, no ground-plane image).
$B_{\mathrm{zpf}}$ is $B_y$ of Eq.~\eqref{S:eq:Bstrip} averaged over the film width; $\delta B_y$ is its peak-to-peak variation over the film,
relative to $B_{\mathrm{zpf}}$. $Z_r^*$, Eq.~\eqref{S:eq:Zrstar}, is the resonator impedance that gives $2g_{ma}=\omega_b$ at that gap. Bold: $2g_{ma}=\omega_b$ with $Z_r=15.3\,\Omega$ and $d<W/2$ ($W=4\,\mu$m); italic: $2g_{ma}=\omega_b$ with $Z_r=15.3\,\Omega$ for $W=2\,\mu$m, at $d>W/2$.}\label{S:tab:gma}
\setlength{\tabcolsep}{4pt}
\begin{tabular}{c|cccc|cccc}
\toprule
 & \multicolumn{4}{c|}{$W=2\,\mu$m} & \multicolumn{4}{c}{$W=4\,\mu$m}\\
$d$ ($\mu$m) & $g_{ma}/2\pi$ (MHz) & $2g_{ma}/\omega_b$ & $\delta B_y$ & $Z_r^*$ ($\Omega$)
 & $g_{ma}/2\pi$ (MHz) & $2g_{ma}/\omega_b$ & $\delta B_y$ & $Z_r^*$ ($\Omega$)\\
\midrule
0.25 & 8.34 & 2.95 & 1.9\% & 133 & 4.58 & 1.62 & 0.2\% & 40\\
0.50 & 6.94 & 2.45 & 3.2\% & 92 & 4.19 & 1.48 & 0.5\% & 34\\
0.75 & 5.80 & 2.05 & 3.6\% & 65 & 3.83 & 1.35 & 0.6\% & 28\\
1.00 & 4.92 & 1.74 & 3.4\% & 46 & 3.50 & 1.24 & 0.8\% & 23\\
1.25 & 4.23 & 1.50 & 3.0\% & 34 & 3.20 & 1.13 & 0.9\% & 20\\
1.50 & 3.69 & 1.31 & 2.5\% & 26 & 2.93 & 1.04 & 0.9\% & 16\\
\textbf{1.60} & 3.51 & 1.24 & 2.4\% & 24 & \textbf{2.827} & \textbf{1.00} & \textbf{0.9\%} & \textbf{15.3}\\
1.75 & 3.26 & 1.15 & 2.1\% & 20 & 2.69 & 0.95 & 0.9\% & 14\\
2.00 & 2.92 & 1.03 & 1.8\% & 16 & 2.48 & 0.88 & 0.8\% & 12\\
2.08 & \textit{2.827} & \textit{1.00} & \textit{1.7\%} & \textit{15.3} & 2.42 & 0.86 & 0.8\% & 11\\
\bottomrule
\end{tabular}
\end{table}
\section{Model and equations of motion}\label{S:sec:model}

\subsection{Hamiltonian of the system}

The Hamiltonian of the system in the lab frame is given by ($\hbar=1$)~\cite{Zhang2016}
\begin{multline}
\hat H = \omega_a\hat a^\dagger\hat a+\omega_b\hat b^\dagger\hat b+\omega_m\hat m^\dagger\hat m+g_{ma}(\hat a+\hat a^\dagger)(\hat m+\hat m^\dagger)
+g_{mb}\hat m^\dagger\hat m(\hat b+\hat b^\dagger)\\
+2\epsilon_d\sqrt{2\kex}(\hat a+\hat a^\dagger)\cos(\omega_dt)
+2\epsilon_s\sqrt{2\kex}(\hat a+\hat a^\dagger)\cos(\omega_st),
\end{multline}
where $\epsilon_d$ and $\epsilon_s$ are the amplitudes of the strong drive and the weak probe fields, respectively,
$\epsilon_{d(s)}=\sqrt{P_{d(s)}/\hbar\omega_{d(s)}}$ with $P$ the incident power, and $\kex$ is the external (port) coupling rate of
the cavity.

To transform into the frame rotating with the drive frequency, we apply the transformation
\begin{align}
\hat a &\to \hat a e^{-i\omega_dt},\\
\hat a^\dagger &\to \hat a^\dagger e^{i\omega_dt},\\
\hat m &\to \hat m e^{-i\omega_dt},\\
\hat m^\dagger &\to \hat m^\dagger e^{i\omega_dt}.
\end{align}
The transformed Hamiltonian is then given by
\begin{multline}
\hat H = \Delta_a\hat a^\dagger\hat a+\omega_b\hat b^\dagger\hat b+\Delta_m\hat m^\dagger\hat m
+g_{ma}\big(\hat a\hat m e^{-2i\omega_dt}+\hat a\hat m^\dagger+\hat a^\dagger\hat m+\hat a^\dagger\hat m^\dagger e^{2i\omega_dt}\big)
+g_{mb}\hat m^\dagger\hat m(\hat b+\hat b^\dagger)\\
+\epsilon_d\sqrt{2\kex}\big(\hat a+\hat a^\dagger+\hat a e^{-2i\omega_dt}+\hat a^\dagger e^{2i\omega_dt}\big)
+\epsilon_s\sqrt{2\kex}\big(\hat a e^{-i(\omega_d-\omega_s)t}+\hat a^\dagger e^{i(\omega_d-\omega_s)t}+\hat a e^{-i(\omega_d+\omega_s)t}+\hat a^\dagger e^{i(\omega_d+\omega_s)t}\big),
\end{multline}
where
\begin{equation*}
\Delta_a=\omega_a-\omega_d,\qquad\Delta_m=\omega_m-\omega_d.
\end{equation*}
Neglecting the fast-oscillating terms at $2\omega_d$ and $\omega_d+\omega_s$ (rotating-wave approximation), we obtain
\begin{multline}
\hat H = \Delta_a\hat a^\dagger\hat a+\omega_b\hat b^\dagger\hat b+\Delta_m\hat m^\dagger\hat m+g_{ma}(\hat a\hat m^\dagger+\hat a^\dagger\hat m)
+g_{mb}\hat m^\dagger\hat m(\hat b+\hat b^\dagger)\\
+\epsilon_d\sqrt{2\kex}(\hat a+\hat a^\dagger)
+\epsilon_s\sqrt{2\kex}\big(\hat a e^{-i(\omega_d-\omega_s)t}+\hat a^\dagger e^{i(\omega_d-\omega_s)t}\big).
\end{multline}

\subsection{Heisenberg--Langevin equations of motion}

We now derive the equations of motion using the Heisenberg--Langevin equation
\begin{equation*}
\dot{\hat{\mathcal O}}=\frac{1}{i\hbar}\big[\hat{\mathcal O},\hat H\big]-\kappa_{\mathcal O}\hat{\mathcal O},
\end{equation*}
where $\kappa_{\mathcal O}\in\{\kappa_a,\kappa_b,\kappa_m\}$ is the (amplitude) damping rate of the corresponding mode and the
input-noise operators have been omitted, since only mean values and the coherent probe response are required.

For the photon mode $\hat a$,
\begin{equation}
[\hat H,\hat a] = -\Delta_a\hat a-g_{ma}\hat m-\epsilon_d\sqrt{2\kex}-\epsilon_s\sqrt{2\kex}e^{i(\omega_d-\omega_s)t},
\end{equation}
so that
\begin{equation}
\dot{\hat a} = (-i\Delta_a-\kappa_a)\hat a-ig_{ma}\hat m-i\epsilon_d\sqrt{2\kex}-i\epsilon_s\sqrt{2\kex}e^{i(\omega_d-\omega_s)t}.\label{S:eq:eom_a}
\end{equation}
For the phonon mode $\hat b$,
\begin{equation}
[\hat H,\hat b] = -\omega_b\hat b-g_{mb}\hat m^\dagger\hat m,
\end{equation}
so that
\begin{equation}
\dot{\hat b} = (-i\omega_b-\kappa_b)\hat b-ig_{mb}\hat m^\dagger\hat m.\label{S:eq:eom_b}
\end{equation}
For the magnon mode $\hat m$,
\begin{equation}
[\hat H,\hat m] = -\Delta_m\hat m-g_{ma}\hat a-g_{mb}(\hat b+\hat b^\dagger)\hat m,
\end{equation}
so that
\begin{equation}
\dot{\hat m} = (-i\Delta_m-\kappa_m)\hat m-ig_{ma}\hat a-ig_{mb}(\hat b+\hat b^\dagger)\hat m.\label{S:eq:eom_m}
\end{equation}

\subsection{Linearisation}

The system is linearised by expanding the mode operators around their classical averages:
\begin{align}
\hat a&=\langle a\rangle+\delta a,\label{S:eq:lin_a}\\
\hat m&=\langle m\rangle+\delta m,\\
\hat b&=\langle b\rangle+\delta b,\label{S:eq:lin_b}
\end{align}
where $\langle a\rangle$, $\langle m\rangle$, $\langle b\rangle$ are the classical averages, and
$\delta a$, $\delta m$, $\delta b$ are the small quantum fluctuations.
Then, in the absence of the weak probe and with the mean-field factorisation
$\langle(\hat b+\hat b^\dagger)\hat m\rangle\simeq(\langle b\rangle+\langle b\rangle^*)\langle m\rangle$, the equations for the classical
averages in the steady state are
\begin{align}
0&=(-i\Delta_a-\kappa_a)\langle a\rangle-ig_{ma}\langle m\rangle-i\epsilon_d\sqrt{2\kex},\label{S:eq:ss_a}\\
0&=(-i\Delta_m-\kappa_m)\langle m\rangle-ig_{ma}\langle a\rangle-ig_{mb}\big(\langle b\rangle+\langle b\rangle^*\big)\langle m\rangle,\label{S:eq:ss_m}\\
0&=(-i\omega_b-\kappa_b)\langle b\rangle-ig_{mb}|\langle m\rangle|^2.
\end{align}

\subsection{Mean-field magnon population}

To calculate the magnon population, we neglect the probe-field term in Eq.~\eqref{S:eq:ss_a} and solve the coupled equations. We begin with
the steady-state equation for the phonon mode,
\begin{equation*}
0=(-i\omega_b-\kappa_b)\langle b\rangle-ig_{mb}|\langle m\rangle|^2.
\end{equation*}
Solving for the steady-state values, we obtain
\begin{align}
\langle b\rangle &= \frac{-ig_{mb}|\langle m\rangle|^2}{i\omega_b+\kappa_b},\\
\langle b\rangle^* &= \frac{ig_{mb}|\langle m\rangle|^2}{-i\omega_b+\kappa_b},
\end{align}
\begin{equation}
\langle b\rangle+\langle b\rangle^* = g_{mb}|\langle m\rangle|^2\left(\frac{-i}{i\omega_b+\kappa_b}+\frac{i}{-i\omega_b+\kappa_b}\right)
= -\frac{2g_{mb}\omega_b}{\omega_b^2+\kappa_b^2}|\langle m\rangle|^2.\label{S:eq:bsum}
\end{equation}
Substituting Eq.~\eqref{S:eq:bsum} into the magnon steady-state equation~\eqref{S:eq:ss_m}, we obtain
\begin{equation*}
0=(-i\Delta_m-\kappa_m)\langle m\rangle-ig_{ma}\langle a\rangle+ig_{mb}\langle m\rangle\frac{2g_{mb}\omega_b}{\omega_b^2+\kappa_b^2}|\langle m\rangle|^2,
\end{equation*}
\begin{equation}
\langle m\rangle = \frac{-ig_{ma}\langle a\rangle}{i\Delta_m+\kappa_m-i\dfrac{2g_{mb}^2\omega_b}{\omega_b^2+\kappa_b^2}|\langle m\rangle|^2}.
\end{equation}
Using the approximation that $2g_{mb}^2|\langle m\rangle|^2/\omega_b\ll\kappa_m$, so that the phonon-induced shift of the magnon
frequency is small compared to the magnon linewidth, we can write the average number of steady-state magnons as
\begin{equation}
|\langle m\rangle|^2 = \frac{g_{ma}^2|\langle a\rangle|^2}{\Delta_m^2+\kappa_m^2}.\label{S:eq:nm}
\end{equation}
Substituting $\langle m\rangle$ into the steady-state equation for $\langle a\rangle$, Eq.~\eqref{S:eq:ss_a},
\begin{equation}
0=(-i\Delta_a-\kappa_a)\langle a\rangle-ig_{ma}\frac{-ig_{ma}\langle a\rangle}{i\Delta_m+\kappa_m}-i\epsilon_d\sqrt{2\kex},
\end{equation}
\begin{equation*}
\left[i\Delta_a+\kappa_a+\frac{g_{ma}^2}{i\Delta_m+\kappa_m}\right]\langle a\rangle=-i\epsilon_d\sqrt{2\kex},
\qquad
\langle a\rangle=\frac{-i\epsilon_d\sqrt{2\kex}}{i\Delta_a+\kappa_a+\dfrac{g_{ma}^2}{i\Delta_m+\kappa_m}},
\end{equation*}
which simplifies to
\begin{equation}
\langle a\rangle=\frac{-i\epsilon_d\sqrt{2\kex}\,(i\Delta_m+\kappa_m)}{(i\Delta_a+\kappa_a)(i\Delta_m+\kappa_m)+g_{ma}^2}.
\end{equation}

\section{Probe response and reflection spectrum}\label{S:sec:probe}

\subsection{Response to the weak probe}

To calculate the reflection coefficient, we insert the expansion \eqref{S:eq:lin_a}--\eqref{S:eq:lin_b} into Eqs.~\eqref{S:eq:eom_a}, \eqref{S:eq:eom_b} and \eqref{S:eq:eom_m}, subtract the
steady-state equations and keep terms linear in the fluctuations. With the enhanced magnomechanical coupling
$G\equiv g_{mb}\langle m\rangle$ and the effective magnon detuning
$\Delta_m'\equiv\Delta_m+g_{mb}(\langle b\rangle+\langle b\rangle^*)\simeq\Delta_m$ [cf.\ Eq.~\eqref{S:eq:nm}],
\begin{equation}
\begin{aligned}
\delta\dot a&=-(i\Delta_a+\kappa_a)\delta a-ig_{ma}\delta m-i\epsilon_s\sqrt{2\kex}\,e^{-i\Omega t},\\
\delta\dot m&=-(i\Delta_m'+\kappa_m)\delta m-ig_{ma}\delta a-iG\,(\delta b+\delta b^\dagger),\\
\delta\dot b&=-(i\omega_b+\kappa_b)\delta b-i\big(G^*\delta m+G\,\delta m^\dagger\big),
\end{aligned}
\end{equation}
where $\Omega\equiv\omega_s-\omega_d$ is the probe--drive offset. We adopt the Fourier convention
$\hat O(t)=\int\frac{d\omega}{2\pi}\,\hat O[\omega]e^{-i\omega t}$, so that $d/dt\to-i\omega$ and
$\hat O^\dagger[\omega]=\big(\hat O[-\omega]\big)^\dagger$, and introduce the bare susceptibilities
\begin{equation}
\chi_a^{-1}[\omega]=\kappa_a+i(\Delta_a-\omega),\qquad
\chi_m^{-1}[\omega]=\kappa_m+i(\Delta_m'-\omega),\qquad
\chi_b^{-1}[\omega]=\kappa_b+i(\omega_b-\omega).
\end{equation}
In the frequency domain the fluctuation equations become
\begin{equation}\label{S:eq:freq}
\begin{aligned}
\chi_a^{-1}[\omega]\,\delta a[\omega]&=-ig_{ma}\,\delta m[\omega]-i\epsilon_s\sqrt{2\kex}\,2\pi\,\delta(\omega-\Omega),\\
\chi_m^{-1}[\omega]\,\delta m[\omega]&=-ig_{ma}\,\delta a[\omega]-iG\big(\delta b[\omega]+\delta b^\dagger[\omega]\big),\\
\chi_b^{-1}[\omega]\,\delta b[\omega]&=-i\big(G^*\delta m[\omega]+G\,\delta m^\dagger[\omega]\big),\\
\big(\chi_b^*[-\omega]\big)^{-1}\delta b^\dagger[\omega]&=+i\big(G\,\delta m^\dagger[\omega]+G^*\delta m[\omega]\big).
\end{aligned}
\end{equation}
Neglecting the terms in $\delta m^\dagger[\omega]$, which are off-resonant by $\sim2|\Delta_m'|$ and negligible in the
resolved-sideband regime $\omega_b\gg\kappa_m$, the mechanics can be eliminated, giving
\begin{equation}
\delta m[\omega]=\frac{-ig_{ma}\,\delta a[\omega]}{\chi_m^{-1}[\omega]+\Sigma_b[\omega]},\qquad
\Sigma_b[\omega]\equiv|G|^2\Big(\chi_b[\omega]-\chi_b^*[-\omega]\Big)
=g_{mb}^2|\langle m\rangle|^2\left[\frac{1}{\kappa_b+i(\omega_b-\omega)}-\frac{1}{\kappa_b-i(\omega_b+\omega)}\right].
\end{equation}

\subsection{Coupled magnon and photon modes}

Substituting $\delta m[\omega]$ into the equation for $\delta a[\omega]$, we obtain
\begin{equation}
\delta a[\omega]=-i\epsilon_s\sqrt{2\kex}\,2\pi\,\delta(\omega-\Omega)\,\chi_a^{\mathrm{eff}}[\omega],\qquad
\chi_a^{\mathrm{eff}}[\omega]\equiv\frac{1}{\chi_a^{-1}[\omega]+\dfrac{g_{ma}^2}{\chi_m^{-1}[\omega]+\Sigma_b[\omega]}}.
\end{equation}
The probe response is therefore non-zero only at $\omega=\Omega$; denoting by $a(\Omega)$ the amplitude of the component
oscillating at this frequency, and using $\Delta_a-\Omega=\omega_a-\omega_s$ and $\Delta_m'-\Omega=\omega_m'-\omega_s$,
\begin{equation}
a(\Omega)=\frac{-i\epsilon_s\sqrt{2\kex}}{\kappa_a+i(\omega_a-\omega_s)+\dfrac{g_{ma}^2}{\kappa_m+i(\omega_m'-\omega_s)+\Sigma_b(\Omega)}},
\end{equation}
with
\begin{equation*}
\Sigma_b(\Omega)=g_{mb}^2|\langle m\rangle|^2\left[\frac{1}{\kappa_b+i(\omega_b-\Omega)}-\frac{1}{\kappa_b-i(\omega_b+\Omega)}\right].
\end{equation*}

\subsection{Input--output theory}

With the drive written as $\epsilon\sqrt{2\kex}(\hat a+\hat a^\dagger)$, the input field is $a_{\mathrm{in}}=-i\epsilon_s$ and the
single-port input--output relation~\cite{PhysRevA.31.3761} $a_{\mathrm{out}}=a_{\mathrm{in}}-\sqrt{2\kex}\,a$ gives, after
removing the common phase factor $-i$,
\begin{equation}
a_{\mathrm{out}}=\epsilon_s-i\sqrt{2\kex}\,a(\Omega).
\end{equation}
Substituting the expression for $a(\Omega)$,
\begin{equation}
a_{\mathrm{out}}=\epsilon_s-\frac{2\kex\epsilon_s}{\kappa_a+i(\omega_a-\omega_s)+\dfrac{g_{ma}^2}{\kappa_m+i(\omega_m'-\omega_s)+\Sigma_b(\Omega)}}.
\end{equation}

\subsection{Reflection spectrum of the probe field}

\begin{figure}[h]
    \centering
    \includegraphics[width=0.5\linewidth]{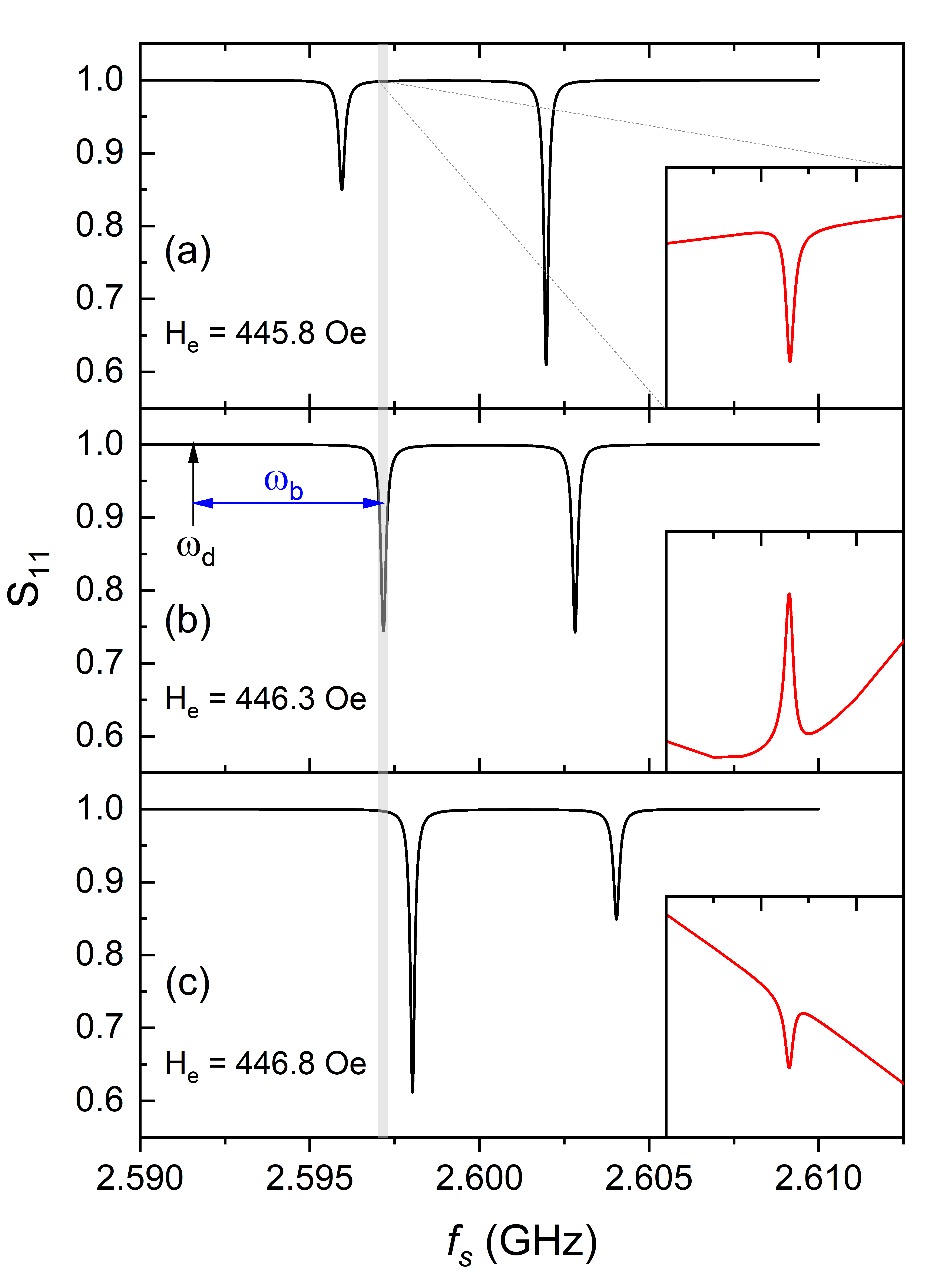}
    \caption{Reflectivity spectrum taken at $H_e$ =  (a) 445.8 Oe, (b) 446.3 Oe and (c) 446.8 Oe with $\phi = \phi_H = 0^\circ$ (non Kerr cancelled). Inset shows zoomed region of spectra showing the change due to the magnon-phonon interaction.}
    \label{S:fig:MMIT}
\end{figure}

The reflection coefficient of the probe field can be calculated as
\begin{equation}
S_{11}=\frac{a_{\mathrm{out}}}{\epsilon_s}
=1-\frac{2\kex}{\kappa_a+i(\omega_a-\omega_s)+\dfrac{g_{ma}^2}{\kappa_m+i(\omega_m'-\omega_s)+\Sigma_b(\Omega)}} .
\end{equation}
An example of the reflectivity spectra, $|S_{11}(f_s)|$, for the non Kerr cancelled case is shown in Fig.~\ref{S:fig:MMIT}
\section{Dynamical backaction}\label{S:sec:backaction}

\subsection{Phonon self-energy and magnon spring effect}

Magnons exert an effective radiation-pressure-like force on the mechanical mode through the magnetoelastic
coupling~\cite{Aspelmeyer20141391}. This leads to a feedback of the magnetic dynamics onto the mechanical vibrations, which gives
rise to a dynamical modification of the mechanical response, commonly referred to as dynamical
backaction~\cite{Potts2021}. In the absence of magnomechanical coupling, the mechanical oscillator is fully described by
its bare susceptibility $\chi_b$, determined solely by its resonance frequency and intrinsic damping. When coupled to the
magnon mode, however, the mechanical susceptibility is modified, resulting in a shift of the mechanical resonance frequency
and a change of its effective damping rate. These modifications are the signature of the magnon-induced phonon self-energy.

In the absence of the probe and neglecting input noise, the linearised fluctuation equations, Eq.~\eqref{S:eq:freq}, read
\begin{align}
\chi_a^{-1}[\omega]\,\delta a[\omega] &= -ig_{ma}\,\delta m[\omega],\label{S:eq:da0}\\
\chi_m^{-1}[\omega]\,\delta m[\omega] &= -ig_{ma}\,\delta a[\omega]-iG\big(\delta b[\omega]+\delta b^\dagger[\omega]\big),\label{S:eq:dm0}\\
\chi_b^{-1}[\omega]\,\delta b[\omega] &= -i\big(G^*\delta m[\omega]+G\,\delta m^\dagger[\omega]\big),\label{S:eq:db0}
\end{align}
where $G=g_{mb}\langle m\rangle$ is the enhanced magnomechanical coupling, which is in general complex (its phase is set by
the drive). From Eq.~\eqref{S:eq:da0},
\begin{equation}
\delta a[\omega]=-ig_{ma}\chi_a[\omega]\,\delta m[\omega].\label{S:eq:a_of_m}
\end{equation}
Substituting Eq.~\eqref{S:eq:a_of_m} into Eq.~\eqref{S:eq:dm0} yields
\begin{equation}
\Big(\chi_m^{-1}[\omega]+g_{ma}^2\chi_a[\omega]\Big)\delta m[\omega]=-iG\big(\delta b[\omega]+\delta b^\dagger[\omega]\big).
\end{equation}
Defining the dressed magnon susceptibility
\begin{equation}
\Xi[\omega]\equiv\frac{1}{\chi_m^{-1}[\omega]+g_{ma}^2\chi_a[\omega]},
\end{equation}
we have
\begin{equation}
\delta m[\omega]=-iG\,\Xi[\omega]\big(\delta b[\omega]+\delta b^\dagger[\omega]\big),\label{S:eq:m_of_b}
\end{equation}
and, taking the Hermitian conjugate of Eq.~\eqref{S:eq:m_of_b} at $-\omega$,
\begin{equation}
\delta m^\dagger[\omega]=+iG^*\,\Xi^*[-\omega]\big(\delta b[\omega]+\delta b^\dagger[\omega]\big).\label{S:eq:mdag_of_b}
\end{equation}
Inserting Eqs.~\eqref{S:eq:m_of_b} and \eqref{S:eq:mdag_of_b} into Eq.~\eqref{S:eq:db0} yields
\begin{align}
\chi_b^{-1}[\omega]\,\delta b[\omega]
&=-i\Big[G^*\big(-iG\,\Xi[\omega]\big)+G\big(iG^*\,\Xi^*[-\omega]\big)\Big]\big(\delta b[\omega]+\delta b^\dagger[\omega]\big)\nonumber\\
&=-|G|^2\Big(\Xi[\omega]-\Xi^*[-\omega]\Big)\big(\delta b[\omega]+\delta b^\dagger[\omega]\big).
\end{align}
We therefore identify the magnon-induced phonon self-energy
\begin{equation}
\Sigma_0[\omega]\equiv|G|^2\Big(\Xi[\omega]-\Xi^*[-\omega]\Big),
\end{equation}
so that the phonon equation becomes the coupled $(b,b^\dagger)$ relation
\begin{equation}
\chi_b^{-1}[\omega]\,\delta b[\omega]=-\Sigma_0[\omega]\big(\delta b[\omega]+\delta b^\dagger[\omega]\big).\label{S:eq:db_coupled}
\end{equation}
Taking the Hermitian conjugate of Eq.~\eqref{S:eq:db_coupled} at $-\omega$, using $\big(\delta b[-\omega]\big)^\dagger=\delta b^\dagger[\omega]$ and
$\Sigma_0^*[-\omega]=-\Sigma_0[\omega]$, gives
\begin{equation}
\big(\chi_b^*[-\omega]\big)^{-1}\delta b^\dagger[\omega]=+\Sigma_0[\omega]\big(\delta b[\omega]+\delta b^\dagger[\omega]\big),
\end{equation}
which, solved for $\delta b^\dagger[\omega]$, yields
\begin{equation}
\delta b^\dagger[\omega]=\frac{\Sigma_0[\omega]}{\big(\chi_b^*[-\omega]\big)^{-1}-\Sigma_0[\omega]}\,\delta b[\omega].
\end{equation}
Therefore,
\begin{equation}\label{S:eq:bsum_b}
\delta b[\omega]+\delta b^\dagger[\omega]
=\left[1+\frac{\Sigma_0[\omega]}{\big(\chi_b^*[-\omega]\big)^{-1}-\Sigma_0[\omega]}\right]\delta b[\omega]
=\frac{\big(\chi_b^*[-\omega]\big)^{-1}}{\big(\chi_b^*[-\omega]\big)^{-1}-\Sigma_0[\omega]}\,\delta b[\omega].
\end{equation}
Substituting Eq.~\eqref{S:eq:bsum_b} into Eq.~\eqref{S:eq:db_coupled} gives the closed equation
\begin{equation}
\chi_b^{-1}[\omega]\,\delta b[\omega]
=-\Sigma_0[\omega]\left[1+\frac{\Sigma_0[\omega]}{\big(\chi_b^*[-\omega]\big)^{-1}-\Sigma_0[\omega]}\right]\delta b[\omega].
\end{equation}
Bringing the interaction-induced term to the left-hand side, the dressed mechanical response can be written as
\begin{equation}
\big(\chi_b^{-1}[\omega]-i\Sigma[\omega]\big)\,\delta b[\omega]=0,
\end{equation}
which identifies the phonon self-energy as
\begin{equation}\label{S:eq:Sigma_full}
\Sigma[\omega]
=i|G|^2\Big(\Xi[\omega]-\Xi^*[-\omega]\Big)
\left[1+\frac{|G|^2\big(\Xi[\omega]-\Xi^*[-\omega]\big)}{\big(\chi_b^*[-\omega]\big)^{-1}-|G|^2\big(\Xi[\omega]-\Xi^*[-\omega]\big)}\right].
\end{equation}
If the mixing between $\delta b$ and $\delta b^\dagger$ is negligible, i.e.\ $\big|\Sigma_0[\omega]\,\chi_b^*[-\omega]\big|\ll1$
(equivalently $|\Sigma_0|\ll2\omega_b$ near $\omega\simeq\omega_b$), the bracket in Eq.~\eqref{S:eq:Sigma_full} can be approximated by unity,
yielding
\begin{equation}
\Sigma[\omega]\simeq i|G|^2\Big(\Xi[\omega]-\Xi^*[-\omega]\Big),
\end{equation}
which is the final expression for the phonon self-energy. Since
$\chi_b^{-1}[\omega]-i\Sigma[\omega]=\big(\kappa_b+\mathrm{Im}\,\Sigma[\omega]\big)+i\big(\omega_b-\mathrm{Re}\,\Sigma[\omega]-\omega\big)$,
in the weak-coupling limit the magnon--phonon interaction shifts the mechanical resonance by
$\delta\omega_b=-\mathrm{Re}\,\Sigma[\omega_b]$, referred to as the magnon spring effect, and adds a damping rate
$\Gamma_{\mathrm{mag}}=2\,\mathrm{Im}\,\Sigma[\omega_b]$, the magnomechanical damping. The resulting mechanical frequency and
(energy) linewidth are therefore
\begin{equation}
\tilde\omega_b=\omega_b+\delta\omega_b,\qquad\Gamma_{\mathrm{tot}}=\Gamma_b+\Gamma_{\mathrm{mag}},\qquad\Gamma_b\equiv2\kappa_b.
\end{equation}

\subsection{Cooperativity and backaction cooling}

\subsubsection{Definition}
The magnomechanical cooperativity is the ratio of the backaction damping to the intrinsic mechanical
damping,
\begin{equation}
C\equiv\frac{\Gamma_{\mathrm{mag}}}{\Gamma_b}=\frac{\mathrm{Im}\,\Sigma[\omega_b]}{\kappa_b},
\qquad\Gamma_{\mathrm{tot}}=\Gamma_b(1+C),
\label{S:eq:Cdef}
\end{equation}
with $\Sigma$ the phonon self-energy and $\Gamma_b=2\kappa_b$ (previous section). Equation~\eqref{S:eq:Cdef} is exact within the
linearised model and is used for all numerical values below. A closed form follows in the polariton basis.

\subsubsection{Polariton basis}
The magnon--photon part of the Hamiltonian,
$\omega_a\hat a^\dagger\hat a+\omega_m\hat m^\dagger\hat m+g_{ma}(\hat a^\dagger\hat m+\hat m^\dagger\hat a)$, {\color{black}has the eigenfrequencies (polaritons)~\cite{Zhang2014,Hou2019}
\begin{equation}
\omega_\pm=\frac{\omega_a+\omega_m}{2}\pm\sqrt{\left(\frac{\omega_a-\omega_m}{2}\right)^2+g_{ma}^2},
\label{S:eq:wpm}
\end{equation}
and} is diagonalised by
\begin{equation}
\hat a=\cos\theta\,\hat p_-+\sin\theta\,\hat p_+,\qquad\hat m=-\sin\theta\,\hat p_-+\cos\theta\,\hat p_+,\qquad
\cos2\theta=\frac{\omega_m-\omega_a}{\sqrt{(\omega_m-\omega_a)^2+4g_{ma}^2}},\quad0\le\theta\le\frac\pi2,
\label{S:eq:theta}
\end{equation}
i.e.\ $\tan2\theta=2g_{ma}/(\omega_m-\omega_a)$ with $2\theta$ taken in $[0,\pi]$, so that the lower polariton $\hat p_-$ (frequency
$\omega_-$, Eq.~\eqref{S:eq:wpm}) is photon-like for $\omega_m\gg\omega_a$ ($\theta\to0$) and magnon-like for $\omega_m\ll\omega_a$
($\theta\to\pi/2$). Its magnon fraction is $\sin^2\theta$ and, for $\omega_+-\omega_-\gg|\kappa_a-\kappa_m|$, its damping rate is
\begin{equation}
\kappa_-=\kappa_a\cos^2\theta+\kappa_m\sin^2\theta .
\label{S:eq:kminus}
\end{equation}
In this basis the drive term becomes $\epsilon_d\sqrt{2\kex}\cos\theta\,(\hat p_-+\hat p_-^\dagger)$, and the magnomechanical
interaction
contains $g_{mb}\sin^2\theta\,\hat p_-^\dagger\hat p_-(\hat b+\hat b^\dagger)$, plus terms involving $\hat p_+$.

\subsubsection{Single-polariton limit}
Keeping only $\hat p_-$ and driving one phonon frequency below it, $\omega_d=\omega_--\omega_b$,
the steady-state amplitude is $\langle p_-\rangle=-i\epsilon_d\sqrt{2\kex}\cos\theta/(\kappa_-+i\omega_b)$, and the enhanced coupling is
$G_-=g_{mb}\sin^2\theta\langle p_-\rangle$. With the single-mode susceptibility $\chi_-[\omega]=[\kappa_-+i(\omega_b-\omega)]^{-1}$
the self-energy is $\Sigma=i|G_-|^2(\chi_-[\omega]-\chi_-^*[-\omega])$, so that
\begin{equation}
\mathrm{Im}\,\Sigma[\omega_b]=|G_-|^2\left[\frac1{\kappa_-}-\frac{\kappa_-}{\kappa_-^2+4\omega_b^2}\right]\simeq\frac{|G_-|^2}{\kappa_-}
\qquad(\omega_b\gg\kappa_-).
\end{equation}
The second term is the (suppressed) Stokes contribution. Using $\epsilon_d^2=P_d/\hbar\omega_d$ and $\omega_b^2+\kappa_-^2\simeq\omega_b^2$,
Eq.~\eqref{S:eq:Cdef} gives
\begin{equation}
C_{pol}\simeq\frac{|G_-|^2}{\kappa_-\kappa_b}
=\frac{P_d\,\kex\,g_{mb}^2}{\hbar\omega_d\,\omega_b^2\,\kappa_b}\,
\frac{2\sin^4\theta\cos^2\theta}{\kappa_a\cos^2\theta+\kappa_m\sin^2\theta} .
\label{S:eq:Cpol}
\end{equation}
The factor $\sin^4\theta$ is the magnon fraction of the polariton entering the magnetoelastic coupling twice, $\cos^2\theta$ is
the photon fraction through which it is driven, and the denominator is its linewidth; their product peaks on the
magnon-like side of the anticrossing.

Equation~\eqref{S:eq:Cpol} neglects the upper polariton, which is detuned from the drive by
$\omega_+-\omega_d=\omega_b+\sqrt{(\omega_m-\omega_a)^2+4g_{ma}^2}$. For $2g_{ma}=\omega_b$ this is only $2\omega_b$ at the anticrossing, so $\hat p_+$ is also driven, off resonance. Both
polaritons are driven through their photon components, $\cos\theta$ for $\hat p_-$ and $\sin\theta$ for $\hat p_+$, and since the drive
lies below both they respond with the same sign, $\langle p_\pm\rangle\simeq-\epsilon_d\sqrt{2\kex}\,c_\pm/(\omega_\pm-\omega_d)$ with
$c_-=\cos\theta$ and $c_+=\sin\theta$. The magnon, however, enters the two polaritons with opposite signs,
$\hat m=-\sin\theta\,\hat p_-+\cos\theta\,\hat p_+$ [Eq.~\eqref{S:eq:theta}], so the two contributions to the magnon amplitude partly cancel:
\begin{equation}
\langle m\rangle\simeq\epsilon_d\sqrt{2\kex}\,\sin\theta\cos\theta\left[\frac{1}{\omega_--\omega_d}-\frac{1}{\omega_+-\omega_d}\right].
\label{S:eq:m_twopol}
\end{equation}
At the anticrossing, $\theta=\pi/4$, $\omega_--\omega_d=\omega_b$ and $\omega_+-\omega_d=2\omega_b$, the bracket is $1/2\omega_b$ instead of
the single-polariton value $1/\omega_b$, so $\langle m\rangle=\epsilon_d\sqrt{2\kex}/4\omega_b$ is half of the single-polariton amplitude.
This agrees with the bare-mode result $\langle m\rangle=g_{ma}\epsilon_d\sqrt{2\kex}/[(\omega_a-\omega_d)(\omega_m-\omega_d)-g_{ma}^2]$ for
$\kappa_{a,m}\ll\omega_b$. Since $G_-\propto\langle m\rangle$, $|G_-|^2$ and hence $C$ are four times smaller than Eq.~\eqref{S:eq:Cpol}:
near the anticrossing Eq.~\eqref{S:eq:Cpol} overestimates the exact $C$ of Eq.~\eqref{S:eq:Cdef} by a factor of about 4
($C_{\mathrm{pol}}=50.5$ against $C=12.6$ at $\He^{(0)}$, Table~\ref{S:tab:retuned}).
The two agree when $|\omega_m-\omega_a|\gg\omega_b$. The exact value was also checked against the mechanical eigenvalue of the
drift matrix $A$, $\mathrm{Re}\,\lambda_b=-\kappa_b(1+C)$.

\subsubsection{Backaction cooling}
At $T_{\mathrm{bath}}=20$\,mK the thermal occupations of the cavity and magnon modes, $\bar n_{a,m}=$
$[\exp(\hbar\omega_{a,m}/k_BT_{\mathrm{bath}})-1]^{-1}\approx2\times10^{-3}$, are negligible, while the mechanical mode has
\begin{equation}
n_b^i=\frac1{\exp(\hbar\omega_b/k_BT_{\mathrm{bath}})-1}=73.2 .
\end{equation}
In the weak-coupling, resolved-sideband regime the backaction damping $\Gamma_{\mathrm{mag}}=C\Gamma_b$ couples the mechanics to
an effectively zero-temperature bath, and the steady-state phonon number is~\cite{Aspelmeyer20141391}
\begin{equation}
n_b=\frac{n_b^i+C\,n_{\min}}{1+C},\qquad n_{\min}=\left(\frac{\kappa_-}{2\omega_b}\right)^2,
\label{S:eq:nb}
\end{equation}
which reduces to $n_b\simeq n_b^i/(1+C)$ for $C\,n_{\min}\ll n_b^i$. Correspondingly the effective linewidth is
$\tilde\kappa_b=\kappa_b(1+C)$ and the effective mode temperature $T_{\mathrm{eff}}\simeq T_{\mathrm{bath}}/(1+C)$. Ground-state cooling,
$n_b<1$, requires $C>n_b^i$; the values of $C$ allowed by the linear-regime condition are given in Tables~\ref{S:tab:window} and \ref{S:tab:retuned}. All values of $n_b$ use the
exact $C$ of Eq.~\eqref{S:eq:Cdef}; $C_{\mathrm{pol}}$ is given only for comparison. \textcolor{black}{Here $\kappa_-$ applies to the retuned drive, which cools via the lower polariton; at the triple resonance the anti-Stokes sideband falls on the upper polariton, and $\kappa_-$ is replaced by its half-width $\kappa_+=(\kappa_a+\kappa_m)/2$.} With $\kappa_\mp/2\pi\approx0.1$\,MHz at the anticrossing,
$n_{\min}\approx7\times10^{-5}$, so $C\,n_{\min}\ll n_b^i$ and $n_b=n_b^i/(1+C)$.

\section{List of parameters}\label{S:sec:params}

\begin{table}[H]
\centering
\caption{List of constants and parameters used in the calculation (Kerr-cancelled design, $T_{\mathrm{bath}}=20$\,mK). All damping
rates are amplitude (half-width) rates.}\label{S:tab:params}
\begin{tabular}{lcc}
\toprule
Parameter & Value & Unit\\
\midrule
Film $\Lm\times\wm\times t_{\mathrm m}$ & $4\times0.65\times0.04$ & $\mu$m$^3$\\
Resonator $\LR\times w_{\mathrm R}$, bow-tie section heights & $8\times0.65$, $0.092+0.277$ & $\mu$m\\
Beam angle \textcolor{black}{$\phi$}, field angle $\phi_H$ (from $[100]$) & $10.8^\circ$, $4.31^\circ$ & --\\
Bias field $\He$ \textcolor{black}{(applied)} & 386.6 & Oe\\
$\Ms$, $K_1$ & 196, $-2.5\times10^{4}$ & emu\,cm$^{-3}$, erg\,cm$^{-3}$\\
$\gam$ & $1.76\times10^{7}$ & rad\,s$^{-1}$\,Oe$^{-1}$\\
$\omega_a$, $\omega_m$ & $2\pi\times2.600\times10^{9}$ & rad\,s$^{-1}$\\
$\omega_b$ & $2\pi\times5.654\times10^{6}$ & rad\,s$^{-1}$\\
$g_{ma}$ & $\omega_b/2=2\pi\times2.827\times10^{6}$ & rad\,s$^{-1}$\\
$g_{mb}$ (bow-tie) & $2\pi\times39.6$ & rad\,s$^{-1}$\\
$\kex$ & $2\pi\times25\times10^{3}$ & rad\,s$^{-1}$\\
$\kappa_a$ & $2\pi\times65\times10^{3}$ & rad\,s$^{-1}$\\
$\kappa_m$ & $2\pi\times130\times10^{3}$ & rad\,s$^{-1}$\\
$\kappa_b$ & $2\pi\times500$ & rad\,s$^{-1}$\\
$K_{\mathrm{eff}}$, $|K_2|$ (Sec.~\ref{S:sec:kerr}) & $2\pi\times0.058$, $2\pi\times2.07\times10^{-8}$ & rad\,s$^{-1}$\\
Bath temperature $T_{\mathrm{bath}}$ & 20 & mK\\
\bottomrule
\end{tabular}
\end{table}
\section{Magnon Kerr coefficient}\label{S:sec:kerr}

The leading nonlinearity of the magnon mode is the self-Kerr term, together with the next order in the magnon number,
\begin{equation}
\hat H_{\mathrm K}=\hbar K_m\big(\hat m^\dagger\hat m\big)^2+\hbar K_2\big(\hat m^\dagger\hat m\big)^3 ,
\label{S:eq:HKerr}
\end{equation}
which follows from expanding the magnetic energy (Zeeman, shape and magnetocrystalline anisotropy) in the Holstein--Primakoff
boson; each additional power of $\hat m^\dagger\hat m$ carries a further factor $1/S$, so $K_m\propto1/\Vm$ and $K_2/K_m\sim1/S\sim10^{-9}$.
In this section we derive $K_m$ for the film of the device and show that it can be cancelled by the orientation of the beam \textcolor{black}{(Sec.~\ref{S:sec:kerr_cancel})}, in which case $K_2$
becomes relevant. The values are collected in Table~\ref{S:tab:kerr} and are used in Sec.~\ref{S:sec:stability}.

\subsection{Macrospin model}
For the uniform (Kittel-like) mode the magnetisation is described by a macrospin $\hat{\mathbf S}$ of length $S=\Ms\Vm/\gam\hbar$,
with $\mathbf m=\hat{\mathbf S}/S$. The energy contains the Zeeman term, the demagnetising energy of the rectangular film,
$2\pi\Ms^2\Vm\sum_iN_im_i^2$, with the demagnetising factors of a rectangular prism~\cite{Aharoni1998}, $N_x=0.9065$ (normal),
$N_y=0.0810$ (width) and $N_z=0.0125$ (length) for $4\,\mu\mathrm m\times650\,\mathrm{nm}\times40$\,nm, and the cubic anisotropy
$E_c=K_1\Vm(\alpha_1^2\alpha_2^2+\alpha_2^2\alpha_3^2+\alpha_3^2\alpha_1^2)$ of the (001) film, with $\alpha_i$ the direction cosines along the
cubic axes. With the static magnetisation along $z$ and $2\pi\Ms^2\Vm/(\hbar S^2)=2\pi\gam\Ms/S$, the Zeeman and demagnetising
energies read, up to a constant,
\begin{equation}
\frac{\hat H}{\hbar}=-\omega_H\hat S_z+\frac{\omega_x}{2S}\hat S_x^2+\frac{\omega_y}{2S}\hat S_y^2,\qquad \omega_H=\gam\textcolor{black}{\Heff},\quad
\omega_x=4\pi\gam\Ms(N_x-N_z),\quad\omega_y=4\pi\gam\Ms(N_y-N_z).
\label{S:eq:dK1}
\end{equation}
The thin-film limit is $\omega_x=\omega_M\equiv4\pi\gam\Ms$, $\omega_y=0$.

\subsection{Shape contribution}\label{S:sec:Ksh}
We first derive the Kerr coefficient of Eq.~\eqref{S:eq:dK1} alone, i.e.\ without magnetocrystalline anisotropy. The
Holstein--Primakoff representation with a boson $\hat h$, $[\hat h,\hat h^\dagger]=1$, expanded to the order required for the
quartic terms, is
\begin{equation}
\hat S_z=S-\hat h^\dagger\hat h,\qquad
\hat S_+=\sqrt{2S-\hat h^\dagger\hat h}\;\hat h\simeq\sqrt{2S}\Big(1-\frac{\hat h^\dagger\hat h}{4S}\Big)\hat h,\qquad
\hat S_-=\hat S_+^\dagger .
\label{S:eq:dK2}
\end{equation}
Introducing $\hat X\equiv\hat h+\hat h^\dagger$, $\hat P\equiv-i(\hat h-\hat h^\dagger)$, $\hat Y\equiv\hat h^\dagger\hat X\hat h$ and
$\hat Y'\equiv\hat h^\dagger\hat P\hat h$, the transverse components and their squares are
\begin{equation}
\hat S_x=\sqrt{\frac S2}\Big(\hat X-\frac{\hat Y}{4S}\Big),\quad
\hat S_y=\sqrt{\frac S2}\Big(\hat P-\frac{\hat Y'}{4S}\Big),\quad
\hat S_x^2=\frac S2\Big[\hat X^2-\frac{\hat X\hat Y+\hat Y\hat X}{4S}\Big],\quad
\hat S_y^2=\frac S2\Big[\hat P^2-\frac{\hat P\hat Y'+\hat Y'\hat P}{4S}\Big],
\label{S:eq:dK3}
\end{equation}
up to $O(S^{-1})$. Inserting Eqs.~\eqref{S:eq:dK2} and \eqref{S:eq:dK3} into Eq.~\eqref{S:eq:dK1} gives, up to a constant,
$\hat H/\hbar=\hat H_2+\hat H_4$ with
\begin{align}
\hat H_2&=\omega_H\hat h^\dagger\hat h+\frac{\omega_x}{4}\hat X^2+\frac{\omega_y}{4}\hat P^2
=\mathcal A\,\hat h^\dagger\hat h+\frac{\mathcal B}{2}\big(\hat h^2+\hat h^{\dagger2}\big),\qquad
\mathcal A=\omega_H+\frac{\omega_x+\omega_y}{2},\quad\mathcal B=\frac{\omega_x-\omega_y}{2},\label{S:eq:dK4}\\
\hat H_4&=-\frac{\omega_x}{16S}\big(\hat X\hat Y+\hat Y\hat X\big)-\frac{\omega_y}{16S}\big(\hat P\hat Y'+\hat Y'\hat P\big).\label{S:eq:dK5}
\end{align}
The Zeeman term is exactly linear in $\hat h^\dagger\hat h$, i.e.\ in the action of the precession orbit, and contributes no quartic
term: the shape Kerr nonlinearity comes entirely from the demagnetising energy.

The quadratic part is diagonalised by the Bogoliubov transformation
\begin{equation}
\hat h=\cosh r\;\hat m-\sinh r\;\hat m^\dagger,\qquad\tanh2r=\frac{\mathcal B}{\mathcal A},
\qquad e^{4r}=\frac{\mathcal A+\mathcal B}{\mathcal A-\mathcal B}=\frac{\omega_H+\omega_x}{\omega_H+\omega_y}\equiv\epsilon ,
\label{S:eq:dK6}
\end{equation}
which gives $\hat H_2=\omega_m\hat m^\dagger\hat m$ with $\omega_m=\sqrt{(\omega_H+\omega_x)(\omega_H+\omega_y)}$, the Kittel frequency
of the rectangular film [$\sqrt{\omega_H(\omega_H+\omega_M)}$ for a thin film]. The out-of-plane and in-plane fluctuations become
$\hat X=e^{-r}(\hat m+\hat m^\dagger)$ and $\hat P=-ie^{r}(\hat m-\hat m^\dagger)$, i.e.\ $\delta m_x\propto\epsilon^{-1/4}$ and
$\delta m_y\propto\epsilon^{1/4}$, the ellipticity factors of Eqs.~\eqref{S:eq:dmx} - \eqref{S:eq:dmy}; $\epsilon$ is the
stiffness ratio $A_{xx}/A_{yy}$.

Only the part of $\hat H_4$ with two creation and two annihilation operators, $K_m^{\mathrm{sh}}\hat m^\dagger\hat m^\dagger\hat m\hat m$,
shifts the magnon frequency in proportion to the magnon number. Terms such as $\hat m^4$ and $\hat m^{\dagger}\hat m^3$ oscillate at
$\pm4\omega_m$ and $\pm2\omega_m$ and contribute only at second order, which is negligible. Reordering into normal order changes only
the quadratic part, so the coefficient of $\hat m^\dagger\hat m^\dagger\hat m\hat m$ can be read off by replacing $\hat m\to\alpha$,
$\hat m^\dagger\to\alpha^*$ and keeping the $|\alpha|^4$ terms. With $\zeta=\cosh r\,\alpha-\sinh r\,\alpha^*$ for $\hat h$,
\begin{equation}
|\zeta|^2=\cosh2r\,|\alpha|^2-\tfrac12\sinh2r\,\big(\alpha^2+\alpha^{*2}\big),\qquad
(\zeta+\zeta^*)^2=e^{-2r}\big(\alpha^2+\alpha^{*2}+2|\alpha|^2\big),\qquad
-(\zeta-\zeta^*)^2=e^{2r}\big(2|\alpha|^2-\alpha^2-\alpha^{*2}\big),
\label{S:eq:dK8}
\end{equation}
so that $\hat X\hat Y+\hat Y\hat X\to2|\zeta|^2(\zeta+\zeta^*)^2$ and $\hat P\hat Y'+\hat Y'\hat P\to-2|\zeta|^2(\zeta-\zeta^*)^2$, whose
$|\alpha|^4$ parts are
\begin{equation}
|\zeta|^2(\zeta+\zeta^*)^2\Big|_{|\alpha|^4}=\tfrac12\big(1+3e^{-4r}\big)|\alpha|^4 ,\qquad
-|\zeta|^2(\zeta-\zeta^*)^2\Big|_{|\alpha|^4}=\tfrac12\big(1+3e^{4r}\big)|\alpha|^4 .
\label{S:eq:dK10}
\end{equation}
The shape contribution to the Kerr coefficient is therefore
\begin{equation}
K_m^{\mathrm{sh}}=-\frac{\omega_x}{16S}\Big(1+\frac3\epsilon\Big)-\frac{\omega_y}{16S}\big(1+3\epsilon\big),\qquad
\epsilon=\frac{\omega_H+\omega_x}{\omega_H+\omega_y},
\label{S:eq:Ksh}
\end{equation}
which reduces to $K_m^{\mathrm{sh}}=-(\omega_M/16S)[1+3\omega_H/(\omega_H+\omega_M)]$ in the thin-film limit~\cite{Petrosyan2026}.
Since $(\hat m^\dagger\hat m)^2=\hat m^\dagger\hat m^\dagger\hat m\hat m+\hat m^\dagger\hat m$, the same coefficient multiplies
$(\hat m^\dagger\hat m)^2$ in Eq.~\eqref{S:eq:HKerr}, the difference being absorbed into $\omega_m$. Both terms are negative: as the
precession cone opens, $m_z$ decreases, the demagnetising stiffness is reduced and the magnon frequency falls. For the film of the
device $\omega_x/S=2\pi\times5.62$\,s$^{-1}$ and $\omega_y/S=2\pi\times0.430$\,s$^{-1}$ (independent of $\Ms$). At
$\omega_m/2\pi=2.60$\,GHz, $\Ms=196$\,emu\,cm$^{-3}$ requires \textcolor{black}{$\Heff=191.2$}\,Oe, $\epsilon=6.65$, and
\begin{equation}
K_m^{\mathrm{sh}}/2\pi=-0.509-0.563=-1.073\,\mathrm{Hz},
\end{equation}
where the second (in-plane) term is small in prefactor but enhanced by $1+3\epsilon$. For $\Ms=140$\,emu\,cm$^{-3}$
(\textcolor{black}{$\Heff=331.8$}\,Oe, $\epsilon=4.21$), $K_m^{\mathrm{sh}}/2\pi=-0.968$\,Hz. Equation~\eqref{S:eq:Ksh} agrees with the numerical macrospin
calculation to better than $10^{-4}$ [Fig.~\ref{S:fig:Ms}(a)].

\subsection{Dependence of the shape term on geometry, volume, magnetisation and field}\label{S:sec:Kshdep}
\begin{figure}[H]
\centering
\includegraphics[width=0.9\linewidth]{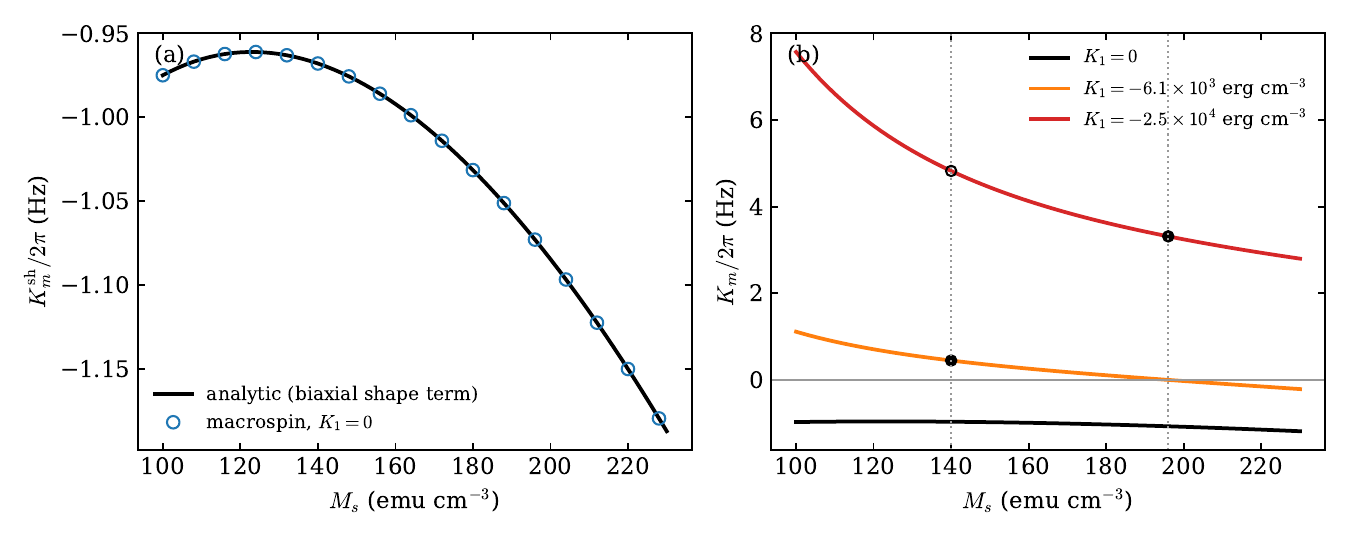}
\caption{Magnon Kerr coefficient of the $4\,\mu\mathrm m\times650\,\mathrm{nm}\times40$\,nm (001) film with the field along $[100]$,
versus the saturation magnetisation at fixed $\omega_m/2\pi=2.60$\,GHz ($\Vm=1.04\times10^{-19}$\,m$^3$). (a) Shape term: Eq.~\eqref{S:eq:Ksh}
(line) and numerical macrospin calculation with $K_1=0$ (circles). (b) Total $K_m$ (numerical macrospin) for $K_1=0$ and for the
room- and low-temperature $K_1$. Filled circles: room- and low-temperature values of Table~\ref{S:tab:kerr}; open circle:
low-temperature $K_1$ with room-temperature $\Ms$. Dotted lines: $\Ms=140$ and 196\,emu\,cm$^{-3}$.}\label{S:fig:Ms}
\end{figure}

\begin{enumerate}
\item \emph{Geometry.} The two terms of Eq.~\eqref{S:eq:Ksh} are set by the out-of-plane and in-plane demagnetising anisotropies,
$N_x-N_z$ and $N_y-N_z$. For a sphere both vanish and $K_m^{\mathrm{sh}}=0$. A finite film width ($N_y>N_z$) adds the in-plane term,
which for the 650-nm-wide film is as large as the out-of-plane one.
\item \emph{Volume.} Since $\omega_{x,y}/S\propto1/\Vm$, $|K_m^{\mathrm{sh}}|\propto1/\Vm$.
\item \emph{Saturation magnetisation.} The prefactors $\omega_{x,y}/S$ do not depend on $\Ms$: the demagnetising stiffness and the
number of spins grow together. The dependence on $\Ms$ enters only through the ellipticity $\epsilon$. At fixed $\omega_m$ a larger
$\Ms$ lowers the field and raises $\epsilon$, which reduces the out-of-plane factor $1+3/\epsilon$ but increases the in-plane factor
$1+3\epsilon$. For the device the second effect wins above $\Ms\approx125$\,emu\,cm$^{-3}$, so $|K_m^{\mathrm{sh}}|$ grows from 0.968\,Hz at
$\Ms=140$ to 1.073\,Hz at $\Ms=196$\,emu\,cm$^{-3}$ [Fig.~\ref{S:fig:Ms}(a)]. (In the thin-film limit, $\omega_y=0$, only the first effect
exists and $|K_m^{\mathrm{sh}}|$ decreases with $\Ms$.)
\item \emph{Bias field.} At fixed $\Ms$ and volume, a larger \textcolor{black}{$\Heff$} makes the precession more circular ($\epsilon\to1$) and
$K_m^{\mathrm{sh}}\to-(\omega_x+\omega_y)/4S$.
\end{enumerate}

\subsection{Cubic anisotropy and total Kerr coefficient}\label{S:sec:Kcub}
For $\He\parallel[100]$ and $K_1<0$ the in-plane cubic anisotropy of the (001) film gives a positive contribution $K_m^{\mathrm c}$ that
exceeds $|K_m^{\mathrm{sh}}|$. Its quadratic part acts as a static field $-H_K$, $H_K=2|K_1|/\Ms$, so the Kittel frequency depends only
on the effective field \textcolor{black}{$\Heff=\He-H_K$, with $\He$ the applied field}. Its quartic part is not of the form of Eq.~\eqref{S:eq:dK5}, and we
obtain $K_m$ and $K_2$ from the precession orbits of the full macrospin energy: for
$\hat H/\hbar=\omega_m\hat m^\dagger\hat m+K_m(\hat m^\dagger\hat m)^2+K_2(\hat m^\dagger\hat m)^3$ the semiclassical energy of an orbit
with action $J=\hbar\langle\hat m^\dagger\hat m\rangle$ is $E=\omega_mJ+K_mJ^2/\hbar+K_2J^3/\hbar^2$, so that
\begin{equation}
K_m=\frac{\hbar}{2}\,\frac{\partial^2E}{\partial J^2}\bigg|_{J\to0},\qquad K_2=\frac{\hbar^2}{6}\,\frac{\partial^3E}{\partial J^3}\bigg|_{J\to0},
\label{S:eq:KEJ}
\end{equation}
which we evaluate by a polynomial fit of $E(J)$ along numerically computed orbits, with the field chosen such that
$\omega_m/2\pi=2.60$\,GHz. For $K_1=0$ this reproduces Eq.~\eqref{S:eq:Ksh}. With the room-temperature constants
($K_1=-6.1\times10^3$\,erg\,cm$^{-3}$, $\Ms=140$\,emu\,cm$^{-3}$) we find $K_m/2\pi=+0.446$\,Hz, and with the low-temperature constants
($K_1=-2.5\times10^4$\,erg\,cm$^{-3}$, $\Ms=196$\,emu\,cm$^{-3}$)
\begin{equation}
K_m/2\pi=+3.31\,\mathrm{Hz},\qquad K_2/2\pi=-1.59\times10^{-8}\,\mathrm{Hz}\qquad(\He\parallel[100],\ \text{20\,mK}).
\label{S:eq:Kfilm}
\end{equation}
The quadratic part of the cubic anisotropy only shifts the field ($H_K=87$ and 255\,Oe), so the shape term is Eq.~\eqref{S:eq:Ksh} at the
effective field (331.8 and 191.2\,Oe), and to first order in the quartic terms the cubic contribution is $K_m^{\mathrm c}=K_m-K_m^{\mathrm{sh}}$.
These are macrospin estimates; for the local (anisotropy) terms a non-uniform mode profile would enhance $K_m$ by
$\langle\psi^4\rangle_{\Vm}\ge1$. Using the mode profile in Fig.~\ref{S:fig:ooomf2}, where in the length direction the profile is close to pinned whilst in the width direction much flatter (partly because only the dynamic charges at the long edges pin the mode) we obtain $\langle\psi^4\rangle_{\Vm}\approx$ 1.5 from the red fits. We note the non-uniform mode profile changes $g_{mb}$ by less than 1.5\% and $g_{ma}$ by 8\%, the latter absorbed into the distance $d$. Scaling $K_m$ and $K_2$ by $\langle\psi^4\rangle \approx 1.5$ and $\langle\psi^6\rangle \approx 2.7$
reduces $n_{\rm th}$ from $7.9\times10^5$ to $5.0\times10^5$, so that $C$ falls from 12.4 to 7.9
at the triple resonance and from 17.1 to 10.9 with the retuned drive ($n_b = 8.2$ and 6.2), and
ground-state cooling requires $Q_b \gtrsim 3.8\times10^4$ (retuned) and $5.2\times10^4$ (triple
resonance). If only the local cubic term is enhanced, the cancellation angle shifts by $\approx 0.8^\circ$.

\begin{table}[H]
\centering
\setlength{\tabcolsep}{5pt}\small
\caption{Magnon Kerr coefficient of the $4\,\mu\mathrm m\times650\,\mathrm{nm}\times40$\,nm (001) film
($\Vm=1.04\times10^{-19}$\,m$^3$) at $\omega_m/2\pi=2.60$\,GHz, with the field along $[100]$. \textcolor{black}{$\He$ is the applied field; for the film}
\textcolor{black}{it equals $\Heff+2|K_1|/\Ms$}. The last column is the ratio of the low- and room-temperature values. The device uses the
Kerr-cancelled orientation of Sec.~\ref{S:sec:kerr}; the $[100]$ values are for reference.}\label{S:tab:kerr}
\begin{tabular}{lccccc}
\toprule
 & \multicolumn{2}{c}{Room temperature} & \multicolumn{2}{c}{Low temperature (20\,mK)} & \\
 & \multicolumn{2}{c}{$K_1=-6.1\times10^3$\,erg\,cm$^{-3}$} & \multicolumn{2}{c}{$K_1=-2.5\times10^4$\,erg\,cm$^{-3}$} & \\
 & \multicolumn{2}{c}{$\Ms=140$\,emu\,cm$^{-3}$} & \multicolumn{2}{c}{$\Ms=196$\,emu\,cm$^{-3}$} & \\
\cmidrule(lr){2-3}\cmidrule(lr){4-5}
 & \textcolor{black}{$\He$} (Oe) & $K_m/2\pi$ (Hz) & \textcolor{black}{$\He$} (Oe) & $K_m/2\pi$ (Hz) & Low/room\\
\midrule
\multicolumn{6}{l}{\emph{Film without cubic anisotropy ($K_1=0$)}}\\
\quad Shape only, Eq.~\eqref{S:eq:Ksh} & 331.8 & $-0.968$ & 191.2 & $-1.073$ & 1.11\\
\addlinespace
\multicolumn{6}{l}{\emph{(001) film, field along $[100]$}}\\
\quad Shape term $K_m^{\mathrm{sh}}$, Eq.~\eqref{S:eq:Ksh} & 418.9 & $-0.968$ & 446.3 & $-1.073$ & 1.11\\
\quad Cubic term $K_m^{\mathrm c}$ & 418.9 & $+1.414$ & 446.3 & $+4.387$ & 3.1\\
\quad Total $K_m$ & 418.9 & $\mathbf{+0.446}$ & 446.3 & $\mathbf{+3.31}$ & 7.4\\
\addlinespace
\multicolumn{6}{l}{\emph{(001) film, Kerr-cancelled orientation (Sec.~\ref{S:sec:kerr})}}\\
\quad Total $K_m$ & -- & -- & 386.6 & $\mathbf{\simeq0}$ ($K_{\mathrm{eff}}=0.058$) & \\
\bottomrule
\end{tabular}
\end{table}

\subsection{Temperature dependence of the total Kerr coefficient}\label{S:sec:KT}
On cooling from room temperature to 20\,mK, $|K_1|$ grows by a factor of 4.1 and $\Ms$ of YIG increases from 140 to
196\,emu\,cm$^{-3}$. The film value grows by a factor of 7.4, because
the shape term nearly cancels the cubic term at room temperature but not at low temperature [Fig.~\ref{S:fig:Ms}(b)]. At fixed $K_1$ a
larger $\Ms$ lowers the cubic term, because $H_K=2|K_1|/\Ms$ and $S\propto\Ms$ both change: raising $|K_1|$ alone (at $\Ms=140$) gives
$+4.83$\,Hz, and raising $\Ms$ to 196 then reduces this to $+3.31$\,Hz. With the field along $[100]$ the device would therefore have
$K_m/2\pi=+3.31$\,Hz, which limits the linear regime to sub-pW drive powers (Sec.~\ref{S:sec:stability}).

\subsection{Cancelling the Kerr coefficient by the orientation of the beam}\label{S:sec:kerr_cancel}
\begin{figure}[H]
\centering
\includegraphics[width=0.5\linewidth]{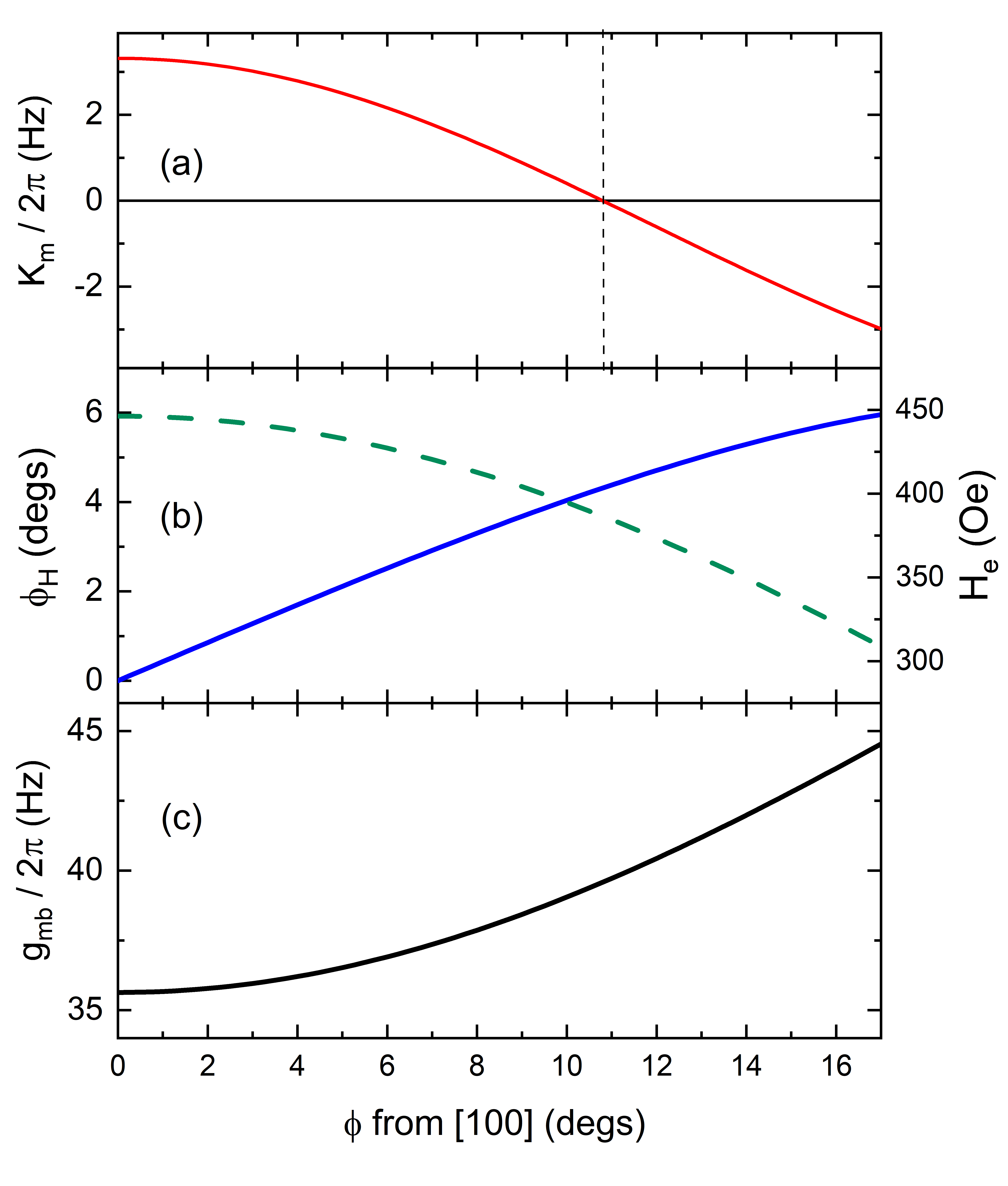}
\caption{Kerr cancellation by the beam orientation, with the static magnetisation held along the beam and
$\omega_m/2\pi=2.60$\,GHz at every angle (low-temperature constants). (a) Kerr coefficient $K_m$ versus the beam angle \textcolor{black}{$\phi$} from
$[100]$. (b) Field direction $\phi_H$ from Eq.~\eqref{S:eq:phiH_align} (solid) and field magnitude \textcolor{black}{$\He$} (dashed). (c) Magnon--phonon
coupling, Eq.~\eqref{S:eq:gmb_orient}, for a rectangular cross-section; the bow-tie values are 1.29 times larger. The dashed vertical line marks the design point, $\phi=10.8^\circ$. }\label{S:fig:kerrcancel}
\end{figure}

For $K_1<0$ the easy axes of bulk YIG are $\langle111\rangle$, which lie out of the film plane. The shape anisotropy of the film,
$4\pi\Ms(N_x-N_z)=2.20$\,kOe against $H_K=2|K_1|/\Ms=255$\,Oe, keeps the static magnetisation in the (001) plane, where the cubic energy
reduces to $\frac{K_1}{4}\sin^22\phi$. Within the plane $[100]$ is therefore the hard direction and $\langle110\rangle$, the in-plane
projections of $\langle111\rangle$, are the easy directions. The out-of-plane components of the cubic energy are retained in the
three-dimensional macrospin energy used below, where they lower the out-of-plane stiffness of the precession. The cubic
contribution to $K_m$ is positive when the magnetisation lies along $[100]$ and negative along the in-plane easy directions
$\langle110\rangle$, while the shape term is negative and nearly independent of the in-plane direction. The total
$K_m$ therefore changes sign at an intermediate in-plane direction of the static magnetisation. Since the shape anisotropy of the
film and the magnetoelastic coupling both refer to the beam axis, we keep the static magnetisation along the beam and rotate the
beam by \textcolor{black}{$\phi$} from $[100]$. In the in-plane picture the static direction \textcolor{black}{$\phi_M$} of $\mathbf M$ (from $[100]$) minimises
\begin{equation}
E_{\mathrm{total}}=-\textcolor{black}{\He}\Ms\cos(\textcolor{black}{\phi_M}-\phi_H)+K_{\mathrm{sh}}\sin^2(\textcolor{black}{\phi_M-\phi})+\frac{K_1}{4}\sin^22\textcolor{black}{\phi_M},\qquad
K_{\mathrm{sh}}=2\pi\Ms^2(N_y-N_z)=1.65\times10^4\,\mathrm{erg\,cm^{-3}},
\label{S:eq:Etot_inplane}
\end{equation}
with $\phi_H$ the field direction. For $K_1<0$ the cubic term pulls $\mathbf M$ from the beam towards the in-plane easy direction $[110]$; setting \textcolor{black}{$\phi_M=\phi$}
in \textcolor{black}{$\partial E_{\mathrm{total}}/\partial\phi_M=0$} gives the field direction that holds $\mathbf M$ along the beam,
\begin{equation}
\textcolor{black}{\He}\Ms\sin(\textcolor{black}{\phi}-\phi_H)=-\frac{K_1}{2}\sin4\textcolor{black}{\phi} ,
\label{S:eq:phiH_align}
\end{equation}
which does not involve $K_{\mathrm{sh}}$. For every \textcolor{black}{$\phi$} we solve Eq.~\eqref{S:eq:phiH_align} together with
$\omega_m(\textcolor{black}{\He},\phi_H)=2\pi\times2.60$\,GHz, using the full three-dimensional macrospin energy, and evaluate $K_m$, $K_2$ and $g_{mb}$
(Fig.~\ref{S:fig:kerrcancel}). $K_m$ falls from $+3.31$\,Hz at \textcolor{black}{$\phi=0$} and vanishes at
\begin{equation}
\textcolor{black}{\phi}=10.8^\circ,\qquad\phi_H=4.31^\circ,\qquad\He=386.6\,\mathrm{Oe},
\label{S:eq:cancel_point}
\end{equation}
where $g_{mb}/2\pi=39.6$\,Hz for the bow-tie cross-section (30.6\,Hz for a rectangle), 11\% larger than along $[100]$
[Fig.~\ref{S:fig:kerrcancel}(c)]. 

The cancellation is limited by how precisely the field direction can be set. At fixed $\omega_m$, $\partial K_m/\partial\phi_H=
2\pi\times0.581$\,Hz\,deg$^{-1}$; the field magnitude only retunes $\omega_m$ and enters the same way through
$\partial K_m/\partial\He=2\pi\times11.7$\,mHz\,Oe$^{-1}$, which is negligible over the magnon--photon anticrossing. Including the static
magnetostrictive term $K_b$ (Sec.~\ref{S:sec:stability}) and a field-angle stability $\delta\phi=\pm0.1^\circ$, we use the effective Kerr coefficient
\begin{equation}
K_{\mathrm{eff}}=\Big[(K_m+K_b)^2+\Big(\delta\phi\,\frac{\partial K_m}{\partial\phi_H}\Big)^2\Big]^{1/2}=2\pi\times0.058\,\mathrm{Hz},
\label{S:eq:Keff}
\end{equation}
57 times smaller than along $[100]$. With $K_m$ cancelled, the next-order term of Eq.~\eqref{S:eq:HKerr} becomes relevant. From
Eq.~\eqref{S:eq:KEJ}, $|K_2|/2\pi=2.07\times10^{-8}$\,Hz at the design point ($1.59\times10^{-8}$\,Hz along $[100]$); the fit is stable
to about 10\%. $K_2$ is $\sim1/S$ smaller than $K_m$ along $[100]$, but at the magnon numbers allowed by $K_{\mathrm{eff}}$ it accounts
for about 30\% of the nonlinear shift (Sec.~\ref{S:sec:stability}).

\section{Stability and linear-regime power threshold}\label{S:sec:stability}

The analysis above treats the magnon as a harmonic mode and linearises the dynamics around a single, stable steady state.
In this section we derive the conditions under which this is justified: (i) the magnon Kerr nonlinearity must be
negligible, which sets a maximum drive power; (ii) the steady state must be unique (no bistability); (iii) the linearised
dynamics must be stable; and (iv) the Holstein--Primakoff expansion must hold. The Kerr coefficients are those of
Sec.~\ref{S:sec:kerr}: Table~\ref{S:tab:stab} compares the shape-only film, the film with the field along $[100]$ and the
Kerr-cancelled device, and Table~\ref{S:tab:window} gives the operating window of the device as a function of the bias field. All
other parameters are those of Table~\ref{S:tab:params}.

\subsection{Kerr term in the equations of motion}
Adding Eq.~\eqref{S:eq:HKerr} to the Hamiltonian of Sec.~\ref{S:sec:model}, and using
$[\hat m,(\hat m^\dagger\hat m)^2]=(2\hat m^\dagger\hat m+1)\hat m$ and $[\hat m,(\hat m^\dagger\hat m)^3]\simeq3(\hat m^\dagger\hat m)^2\hat m$,
adds $-i(2K_m\hat m^\dagger\hat m+3K_2(\hat m^\dagger\hat m)^2)\hat m$ to $\dot{\hat m}$ in Eq.~\eqref{S:eq:eom_m} (lower-order terms are
absorbed into $\omega_m$). The static magnetostrictive deformation, Eq.~\eqref{S:eq:bsum}, has the same form as the first term, since
$g_{mb}(\langle b\rangle+\langle b\rangle^*)=2K_b|\langle m\rangle|^2$ with $K_b\equiv-g_{mb}^2\omega_b/(\omega_b^2+\kappa_b^2)$; for the
parameters of Table~\ref{S:tab:params}, $K_b/2\pi=-0.28$\,mHz. Below, $K_m$ stands for $K_m+K_b$ and, for the Kerr-cancelled device, for
$K_{\mathrm{eff}}$ of Eq.~\eqref{S:eq:Keff}.

\subsection{Mean-field magnon number with the Kerr term}
In the steady state the Kerr terms shift the magnon detuning, $\Delta_m\to\Delta_m+2K_mn_m+3K_2n_m^2$ with
$n_m\equiv|\langle m\rangle|^2$. Eliminating $\langle a\rangle$ from Eqs.~\eqref{S:eq:ss_a}--\eqref{S:eq:ss_m} gives
\begin{equation}
n_m\Big[\big(\mathcal D+2K_mn_m+3K_2n_m^2\big)^2+\Gamma^2\Big]=\mathcal F^2,
\label{S:eq:cubic}
\end{equation}
where the cavity-dressed magnon detuning, half-linewidth and drive are
\begin{equation}
\mathcal D=\Delta_m-\frac{g_{ma}^2\Delta_a}{\Delta_a^2+\kappa_a^2},\qquad
\Gamma=\kappa_m+\frac{g_{ma}^2\kappa_a}{\Delta_a^2+\kappa_a^2},\qquad
\mathcal F^2=\frac{2\kex g_{ma}^2\epsilon_d^2}{\Delta_a^2+\kappa_a^2},\qquad\epsilon_d^2=\frac{P_d}{\hbar\omega_d}.
\label{S:eq:DGF}
\end{equation}
For $K_m=K_2=0$, Eq.~\eqref{S:eq:cubic} reduces to the linear result
\begin{equation}
n_m^{(0)}=\frac{2\kex g_{ma}^2}{|\mathcal C|^2}\,\frac{P_d}{\hbar\omega_d},\qquad
\mathcal C\equiv(i\Delta_a+\kappa_a)(i\Delta_m+\kappa_m)+g_{ma}^2,\qquad
|\mathcal C|^2=(\Delta_a^2+\kappa_a^2)(\mathcal D^2+\Gamma^2),
\label{S:eq:n0}
\end{equation}
which follows from Eq.~\eqref{S:eq:nm} and the expression for $\langle a\rangle$.

\subsection{Linear-regime power threshold}
The magnon response is linear as long as the nonlinear shift of the magnon frequency is small compared with the magnon linewidth,
\begin{equation}
2|K_m|n_m+3|K_2|n_m^2\le\kappa_m,\qquad\text{i.e.}\qquad
n_m\le n_{\mathrm{th}}\equiv\frac{-2|K_m|+\sqrt{4K_m^2+12|K_2|\kappa_m}}{6|K_2|}\;\xrightarrow{K_2\to0}\;\frac{\kappa_m}{2|K_m|}.
\label{S:eq:nth}
\end{equation}
We use the intrinsic linewidth $\kappa_m$ rather than the dressed $\Gamma\ge\kappa_m$, which makes the criterion conservative. With
Eq.~\eqref{S:eq:n0} this gives the maximum drive power
\begin{equation}
P_{\mathrm{th}}=\frac{\hbar\omega_d\,n_{\mathrm{th}}\,|\mathcal C|^2}{2\kex\,g_{ma}^2}
=\frac{\hbar\omega_d\,n_{\mathrm{th}}\,(\Delta_a^2+\kappa_a^2)(\mathcal D^2+\Gamma^2)}{2\kex\,g_{ma}^2}.
\label{S:eq:Pth}
\end{equation}
$P_{\mathrm{th}}$ depends on the bias field through $\mathcal D$. Its minimum over the field, reached when the dressed magnon is
resonant with the drive ($\mathcal D=0$), is
\begin{equation}
P_{\mathrm{th}}^{\min}=\frac{\hbar\omega_d\,n_{\mathrm{th}}\,\Gamma^2(\Delta_a^2+\kappa_a^2)}{2\kex\,g_{ma}^2},
\label{S:eq:Pthmin}
\end{equation}
which is the relevant limit when the bias field is swept across the magnon resonance at fixed $\omega_d$.

\subsection{Bistability}
For $K_2=0$, writing $u=2K_mn_m$, Eq.~\eqref{S:eq:cubic} reads $h(u)\equiv u[(\mathcal D+u)^2+\Gamma^2]=2K_m\mathcal F^2$.
It has three real solutions with $n_m>0$ if $h(u)$ is non-monotonic on the side $\operatorname{sgn}u=\operatorname{sgn}K_m$,
i.e.\ if $h'(u)=3u^2+4\mathcal Du+\mathcal D^2+\Gamma^2$ has real roots
\begin{equation}
u_\pm=\frac{-2\mathcal D\pm\sqrt{\mathcal D^2-3\Gamma^2}}{3}
\label{S:eq:upm}
\end{equation}
of that sign. Bistability therefore requires
\begin{equation}
K_m\mathcal D<0\qquad\text{and}\qquad|\mathcal D|>\sqrt3\,\Gamma ,
\label{S:eq:bist}
\end{equation}
and occurs for $\mathcal F^2$ between $h(u_+)/2K_m$ and $h(u_-)/2K_m$. At the critical point $|\mathcal D|=\sqrt3\Gamma$,
\begin{equation}
n_c=\frac{\Gamma}{\sqrt3\,|K_m|},\qquad
\mathcal F_c^2=\frac{4\Gamma^3}{3\sqrt3\,|K_m|},\qquad
P_c=\frac{2\hbar\omega_d\,\Gamma^3(\Delta_a^2+\kappa_a^2)}{3\sqrt3\,|K_m|\,\kex\,g_{ma}^2},
\label{S:eq:Pc}
\end{equation}
and $P_c$ is the lowest power at which bistability occurs for any bias field. For $K_2=0$, Eqs.~\eqref{S:eq:Pthmin} and
\eqref{S:eq:Pc} give $P_{\mathrm{th}}^{\min}/P_c=3\sqrt3\,\kappa_m/8\Gamma<1$: a drive below $P_{\mathrm{th}}^{\min}$ excludes bistability
at every bias field. At a fixed operating point that satisfies Eq.~\eqref{S:eq:bist}, however, the onset of bistability can lie below
$P_{\mathrm{th}}$ of Eq.~\eqref{S:eq:Pth}, so both conditions have to be checked. With $K_2\neq0$ we count the positive roots of
Eq.~\eqref{S:eq:cubic} numerically.

\subsection{Linear stability (Routh--Hurwitz)}
Including the Kerr terms, the fluctuations
$\mathbf v=(\delta a,\delta a^\dagger,\delta m,\delta m^\dagger,\delta b,\delta b^\dagger)^{\mathrm T}$ obey
$\dot{\mathbf v}=A\mathbf v+\text{(noise)}$, where the magnon rows of the drift matrix are
\begin{equation}
\delta\dot m=-\big(i\tilde\Delta_m+\kappa_m\big)\delta m-i\big(2K_m+6K_2n_m\big)\langle m\rangle^2\delta m^\dagger-ig_{ma}\delta a
-iG(\delta b+\delta b^\dagger),\qquad\tilde\Delta_m=\Delta_m+4K_mn_m+9K_2n_m^2,
\label{S:eq:dm_kerr}
\end{equation}
together with its Hermitian conjugate, and the photon and phonon rows are those of the fluctuation equations in the probe
section. The linearised detuning contains $4K_mn_m$, twice the mean-field shift, and the Kerr terms couple $\delta m$ to
$\delta m^\dagger$. \textcolor{black}{The fluctuations therefore see a detuning shifted from the mean-field one by $s=2K_mn_m+6K_2n_m^2$, which at $P_{\mathrm{th}}$ lies between $\kappa_m$ and $2\kappa_m$ ($2\pi\times0.13$--0.26\,MHz). Since $s$ is static and set by $n_m$, it is compensated in practice by tuning the drive frequency to maximise the mechanical damping; the values of $C$ quoted in this Supplement refer to this compensated operating point. Without compensation the anti-Stokes sideband is detuned from the cooling polariton and $C$ at the triple resonance would fall by about a factor of two.} The steady state is stable if and only if all eigenvalues of $A$ have negative real parts, which by the
Routh--Hurwitz criterion~\cite{DeJesus1987} is equivalent to the positivity of all Hurwitz determinants of the characteristic
polynomial $\det(\lambda\mathbb 1-A)=\lambda^6+c_1\lambda^5+\dots+c_6$. Two of these conditions have a simple form.
\begin{enumerate}
\item The constant term, $c_6=\det A$. For $G\to0$ and $K_2=0$,
\begin{equation}
\det A=(\Delta_a^2+\kappa_a^2)(\omega_b^2+\kappa_b^2)\Big[\Gamma^2+\big(\mathcal D+2K_mn_m\big)\big(\mathcal D+6K_mn_m\big)\Big],
\label{S:eq:detA}
\end{equation}
so $c_6>0$ requires $\Gamma^2+\mathcal D^2+8K_m\mathcal Dn_m+12K_m^2n_m^2>0$. Comparing with $dh/du$ shows that $c_6$ is positive on the
lower and upper branches of Eq.~\eqref{S:eq:cubic} and negative on the middle branch, which is therefore always unstable. For $K_m=0$, $c_6>0$ holds identically.
\item The mechanical mode. For $|G|\ll\omega_b$, one pair of eigenvalues is $\lambda\simeq-i\tilde\omega_b-\Gamma_{\mathrm{tot}}/2$,
with $\Gamma_{\mathrm{tot}}$ from the magnon-spring section. Stability therefore requires
\begin{equation}
\Gamma_{\mathrm{tot}}=\Gamma_b+\Gamma_{\mathrm{mag}}>0 .
\label{S:eq:Gtot}
\end{equation}
At red-detuned operating points ($\Delta_a=\Delta_m>0$) $\Gamma_{\mathrm{mag}}>0$ and this condition is satisfied. For a blue-detuned
drive $\Gamma_{\mathrm{mag}}<0$ and, since $\Gamma_{\mathrm{mag}}\propto n_m$, the mechanical mode becomes self-oscillating (parametric
instability) above $P_{\mathrm{inst}}$, defined by $\Gamma_{\mathrm{mag}}(P_{\mathrm{inst}})=-\Gamma_b$.
\end{enumerate}
The remaining Hurwitz conditions have no compact form; we evaluate the eigenvalues of $A$ numerically at the operating points.

\subsection{Validity of the Holstein--Primakoff expansion}
The bosonic description requires $n_m\ll2S=2.2\times10^9$. Since $n_{\mathrm{th}}\le7.9\times10^5$ for all cases in
Table~\ref{S:tab:stab}, $n_{\mathrm{th}}/2S<4\times10^{-4}$, so the Kerr threshold, not the Holstein--Primakoff expansion, limits the
linear regime.

\subsection{Numerical values}
Table~\ref{S:tab:stab} lists the thresholds for the parameters of Table~\ref{S:tab:params}, with the cavity and magnon on resonance
($\omega_a=\omega_m$), at the two red-detuned operating points $\Delta_a=\Delta_m=\Delta$ used in the main text: the triple
resonance $\Delta=0.5\,\omega_b$ (drive on the lower polariton, anti-Stokes sideband on the upper polariton, since $2g_{ma}=\omega_b$),
where $\mathcal D/\Gamma=0.008$ and $\Gamma/2\pi=195$\,kHz, and $\Delta=1.5\,\omega_b$, where $\mathcal D/\Gamma=54.9$ and
$\Gamma/2\pi=137$\,kHz. The last column is the threshold for the full detuning sweep of the magnon-spring figure,
$-2\le(\omega_d-\omega_a)/\omega_b\le2$ at fixed field. The Kerr cancellation raises every threshold by a factor of 40 compared
with the field along $[100]$.

\begin{table}[H]
\centering
\setlength{\tabcolsep}{3pt}\small
\caption{Linear-regime thresholds of the device ($\Vm=1.04\times10^{-19}$\,m$^3$, $\omega_a=\omega_m=2\pi\times2.60$\,GHz).
$n_{\mathrm{th}}$ from Eq.~\eqref{S:eq:nth}; $P_{\mathrm{th}}$ at the operating point $\Delta_a=\Delta_m=\Delta$ from Eq.~\eqref{S:eq:Pth};
$P_{\mathrm{th}}^{\min}$, the minimum over the bias field, from Eq.~\eqref{S:eq:Pthmin}; $P_c$, the lowest bistability power over the bias
field, from Eq.~\eqref{S:eq:Pc} with $|K_m|$; last column, minimum of $P_{\mathrm{th}}$ over the drive detuning
$-2\le(\omega_d-\omega_a)/\omega_b\le2$. For the Kerr-cancelled device $K_m$ is $K_{\mathrm{eff}}$ of Eq.~\eqref{S:eq:Keff}.}\label{S:tab:stab}
\resizebox{\linewidth}{!}{%
\begin{tabular}{lccccccc}
\toprule
 & & & & \multicolumn{2}{c}{$P_{\mathrm{th}}$ at operating point} & $P_{\mathrm{th}}^{\min}$ / $P_c$ (pW) & Detuning sweep\\
Case & $K_m/2\pi$ (Hz) & $|K_2|/2\pi$ (Hz) & $n_{\mathrm{th}}$ & $\Delta=0.5\,\omega_b$ & $\Delta=1.5\,\omega_b$ & $\Delta_a=0.5\,\omega_b$ & $P_{\mathrm{th}}$\\
\midrule
Shape only ($K_1=0$), field along $[100]$ & $-1.07$ & $1.1\times10^{-10}$ & $6.1\times10^4$ & 0.50\,pW & 6.7\,nW & 0.50 / 1.2 & 0.50\,pW\\
Field along $[100]$, 20\,mK & $+3.31$ & $1.6\times10^{-8}$ & $2.0\times10^4$ & 0.16\,pW & 2.2\,nW & 0.16 / 0.37 & 0.16\,pW\\
Kerr cancelled, 20\,mK & $0.058$ & $2.1\times10^{-8}$ & $7.9\times10^5$ & 6.5\,pW & 87\,nW & 6.5 / 21 & 6.5\,pW\\
\bottomrule
\end{tabular}}
\end{table}

For the Kerr-cancelled device the Kerr term shifts the magnon number by less than 21\% at $P=P_{\mathrm{th}}$, and
Eq.~\eqref{S:eq:cubic} has a single positive root at both operating points for every power up to 1\,$\mu$W, for either sign of the
residual $K_m$ (with $K_2>0$ the nonlinear shift $2K_mn_m+3K_2n_m^2$ cannot reach $|\mathcal D|$). The largest real part of the
eigenvalues of $A$ at $P_{\mathrm{th}}$ is between $-13.0\kappa_b$ and $-4.7\kappa_b$ (that of the magnomechanically damped phonon),
so the system is stable.

\subsection{Operating window of the Kerr-cancelled device}\label{S:sec:window}
We now fix the orientation to the design point, Eq.~\eqref{S:eq:cancel_point}, and sweep the bias field at fixed cavity frequency
$\omega_a/2\pi=2.600$\,GHz, taking $\omega_m(\He)$, $g_{mb}(\He)$, $K_m(\He)$ and $K_2(\He)$ from the macrospin model
($d\omega_m/d\He=2\pi\times3.34$\,MHz\,Oe$^{-1}$, so the anticrossing, $2g_{ma}=\omega_b$, is traversed within about $\pm1$\,Oe of
$\He^{(0)}=386.6$\,Oe). At each field $K_{\mathrm{eff}}(\He)=[\textcolor{black}{(K_m(\He)+K_b)^2}+(0.1^\circ\times0.581\,\mathrm{Hz\,deg^{-1}})^2]^{1/2}$. We consider
the two drives of \textcolor{black}{ Fig.~4a of the main text: (a) the triple resonance, $\omega_d=\omega_a-0.5\,\omega_b$, at a fixed power, and (b) a drive
retuned at each field to one mechanical frequency below the lower polariton, $\omega_d=\omega_-(\He)-\omega_b$, at the Kerr threshold
$P_{\mathrm{th}}(\He)$. Both are red-detuned, so that $\Gamma_{\mathrm{mag}}>0$ and the system is stable below $P_{\mathrm{th}}(\He)$.}
The results are given in Tables~\ref{S:tab:window} and \ref{S:tab:retuned}, with $C$ the exact cooperativity, Eq.~\eqref{S:eq:Cdef},
$C_{\mathrm{pol}}$ the single-polariton estimate, Eq.~\eqref{S:eq:Cpol}, and $n_b=n_b^i/(1+C)$ at $T_{\mathrm{bath}}=20$\,mK ($n_b^i=73.2$).

\begin{table}[H]
\centering
\setlength{\tabcolsep}{6pt}
\caption{Kerr-cancelled device (\textcolor{black}{$\phi=10.8^\circ$}, $\phi_H=4.31^\circ$) at the triple resonance, $\omega_d=\omega_a-0.5\,\omega_b$
[\textcolor{black}{Fig.~4(a)} of the main text], versus the bias field, with $\delta=\omega_m-\omega_a$ and the parameters of Table~\ref{S:tab:params}:
the Kerr threshold $P_{\mathrm{th}}(\He)$, and $C$ and $n_b$ at a fixed drive of 6.4\,pW, the largest power that is linear over the
whole field range 385.5 to 387.8\,Oe.}\label{S:tab:window}
{\small
\begin{tabular}{ccccc}
\toprule
$\He$ (Oe) & $\delta/2\pi$ (MHz) & $P_{\mathrm{th}}$ (pW) & $C$ & $n_b$\\
\midrule
386.0 & $-1.99$ & 676 & 0.001 & 73.1\\
386.3 & $-0.99$ & 172 & 0.017 & 72.0\\
386.5 & $-0.32$ & 24 & 0.91 & 38.3\\
\textbf{386.6} & \textbf{0} & \textbf{6.5} & \textbf{12.4} & \textbf{5.5}\\
386.7 & $+0.35$ & 27 & 0.72 & 42.5\\
386.9 & $+1.01$ & 182 & 0.016 & 72.1\\
387.2 & $+2.01$ & 696 & 0.001 & 73.1\\
\bottomrule
\end{tabular}}
\end{table}

At the triple resonance the drive is resonant with the lower polariton, so very little power is needed: 6.4\,pW keeps the whole
field sweep linear and gives $C=12.4$ and $n_b=5.5$ at $\He^{(0)}$, with \textcolor{black}{$C>1$ only within $\approx\pm0.1$\,Oe of $\He^{(0)}$ ($C=0.91$ at 386.5\,Oe and 0.72 at 386.7\,Oe, Table~\ref{S:tab:window})}. Along $[100]$, by
contrast, the largest power that is linear at $\He^{(0)}$ is 0.16\,pW, which gives $C=0.25$, so $C>1$ is reached only with the Kerr
cancellation.

\emph{Retuned drive.} The triple resonance exists only at the anticrossing, where the splitting $2g_{ma}$ equals $\omega_b$. A drive
that follows the lower polariton, $\omega_d=\omega_-(\He)-\omega_b$, keeps the anti-Stokes sideband resonant with $\hat p_-$ at every
field, so the operating point can be moved to the magnon-like side of the anticrossing. There the magnon fraction $\sin^2\theta$ of
the polariton, which carries the magnetoelastic coupling, increases towards 1, and its linewidth, Eq.~\eqref{S:eq:kminus}, approaches
$\kappa_m$; the price is a smaller photon fraction $\cos^2\theta$, through which the polariton is driven, so that more power is needed
to reach the same magnon number. Since $C$ is limited by the magnon number at the Kerr threshold, not by the power, the drive is set to
$P=P_{\mathrm{th}}(\He)$ at each field. Away from $\He^{(0)}$, however, $K_m(\He)$ grows again and the allowed magnon number falls, so
$C$ has a maximum, $C=17.1$ and $n_b=4.05$ at $\He=384.5$\,Oe, where the lower polariton is 89\% magnon (Table~\ref{S:tab:retuned}). At
the anticrossing the retuned drive coincides with $\omega_d=\omega_a-1.5\,\omega_b$: it is detuned by $\omega_b$ from the lower polariton,
the magnon number per watt is about $10^4$ times smaller than at the triple resonance, and $C=12.6$ ($n_b=5.4$) requires 86.9\,nW,
against 6.5\,pW for the same $C$ at the triple resonance. The single-polariton estimate $C_{\mathrm{pol}}$, Eq.~\eqref{S:eq:Cpol}, which
assumes exactly this drive, exceeds the exact $C$ by a factor of 4 at the anticrossing because of the upper polariton
(Sec.~\ref{S:sec:backaction}), and approaches it on the magnon-like side, where the upper polariton is far from the drive. \textcolor{black}{In all cases $n_m\le7.9\times10^5$, more than $10^3$ times below $2S=2.2\times10^9$, so the Holstein--Primakoff expansion holds; the intracavity photon number stays below $3\times10^7$.}

\begin{table}[H]
\centering
\setlength{\tabcolsep}{5pt}
\caption{Kerr-cancelled device with the drive retuned to $\omega_d=\omega_-(\He)-\omega_b$ and $P=P_{\mathrm{th}}(\He)$, with
$\delta=\omega_m-\omega_a$, $\sin^2\theta$ the magnon fraction of the lower polariton, $n_a$ the intracavity photon number, $C$ the
exact cooperativity, $C_{\mathrm{pol}}$ the single-polariton estimate and $n_b=n_b^i/(1+C)$.}\label{S:tab:retuned}
{\small
\begin{tabular}{ccccccccc}
\toprule
$\He$ (Oe) & $\delta/2\pi$ (MHz) & $\omega_d/2\pi$ (GHz) & $\sin^2\theta$ & $P_{\mathrm{th}}$ (nW) & $n_a$ & $C$ & $C_{\mathrm{pol}}$ & $n_b$\\
\midrule
376.0 & $-35.2$ & 2.55894 & 0.99 & 603 & $1.8\times10^6$ & 10.1 & 13.6 & 6.6\\
380.0 & $-21.9$ & 2.57205 & 0.98 & 384 & $2.5\times10^6$ & 13.5 & 21.1 & 5.1\\
382.0 & $-15.3$ & 2.57854 & 0.97 & 268 & $3.1\times10^6$ & 15.5 & 28.1 & 4.4\\
\textbf{384.5} & $\mathbf{-7.0}$ & \textbf{2.58636} & \textbf{0.89} & \textbf{139} & $\mathbf{4.2\times10^6}$ & \textbf{17.1} & \textbf{45.4} & \textbf{4.05}\\
386.0 & $-2.0$ & 2.59036 & 0.67 & 91.8 & $5.8\times10^6$ & 15.1 & 57.1 & 4.5\\
386.6 & 0 & 2.59153 & 0.50 & 86.9 & $7.1\times10^6$ & 12.6 & 50.5 & 5.4\\
388.0 & $+4.7$ & 2.59302 & 0.18 & 112 & $1.3\times10^7$ & 5.7 & 17.8 & 10.9\\
390.0 & $+11.4$ & 2.59368 & 0.05 & 205 & $2.8\times10^7$ & 1.7 & 3.5 & 27.3\\
\bottomrule
\end{tabular}}
\end{table}

Ground-state cooling, $n_b<1$, requires $C>73$. At the retuned optimum this corresponds to a mechanical linewidth
$\kappa_b/2\pi\lesssim120$\,Hz, i.e.\ a mechanical quality factor $\omega_b/2\kappa_b\gtrsim2.4\times10^4$, about four times higher than
assumed here for the uniform magnon mode case \textcolor{black}{ (at the triple resonance, $Q_b\gtrsim3.3\times10^4$). With the simulated mode profile (Sec.~\ref{S:sec:Kcub}) these become $Q_b\gtrsim3.8\times10^4$ (retuned drive) and $5.2\times10^4$ (triple resonance)}.

\subsection{Spin-wave (Suhl) instabilities}\label{S:sec:suhl}

The Kerr threshold of Sec.~\ref{S:sec:stability} limits the self-shift of the driven mode, but it does not exclude the decay
of the driven magnons into other spin-wave modes by three-magnon ($\omega_d\to\omega_\alpha+\omega_\beta$) or four-magnon
($2\omega_d\to\omega_\alpha+\omega_\beta$) scattering, the first and second-order Suhl instabilities \cite{Suhl1957}. At the largest
magnon number used here, $n_m=7.9\times10^5$ (uniform mode; $5.0\times10^5$ with the simulated mode profile), the
mean precession cone angle is $\theta_m=\sqrt{2n_m/S}=2.2^\circ$ ($1.7^\circ$). In an extended film this exceeds the
second-order Suhl threshold. In the nanomagnet the spin-wave spectrum is discrete, and the thresholds are set by how
close the discrete modes lie to the energy-conservation conditions \cite{Rivkin2008}.

\subsubsection{Spin-wave spectrum}

We describe the modes of the magnetic structure by the lowest thickness mode of the dipole--exchange spectrum of Kalinikos and
Slavin \cite{Kalinikos1986}, with standing waves across the width ($m$) and along the length ($l$),
\begin{equation}
f_{m,l}=\frac{\gam}{2\pi}\sqrt{\left(H_i+Dk^2+4\pi\Ms\frac{1-e^{-kt_m}}{kt_m}\right)
\left(H_i+Dk^2+4\pi\Ms\left(1-\frac{1-e^{-kt_m}}{kt_m}\right)\frac{k_{y,m}^2}{k^2}\right)},
\label{S:eq:KS}
\end{equation}
with $k^2=k_{y,m}^2+k_{z,l}^2$, $k_{y,m}=m\pi/\wm$, $k_{z,l}=l\pi/\Lm$ ($z$ along the beam
and the magnetisation), $D=2A/\Ms$, and $A=3.7\times10^{-7}$\,erg\,cm$^{-1}$. $H_i$ is the internal field, which
absorbs the anisotropy and the static demagnetising field. It is fixed by requiring
$f_{1,1}=\omega_m/2\pi=2.600$\,GHz, which gives $H_i=133.0$\,Oe, consistent with $\He-2|K_1|/\Ms=131.5$\,Oe.

Since $k_z\parallel\mathbf{M}$, the $m=1$ branch has the backward-volume character [Fig.~\ref{S:fig:suhl}(a)]. Its
frequency falls from 2.600\,GHz at $l=1$ to a minimum of 2.125\,GHz at $l=15$, and then rises again through the
exchange term. It crosses $f_d$ again between $l=34$ and $l=35$, i.e.\ at a wavelength $2\Lm/l\simeq230$\,nm, where
the spacing of adjacent modes is 41--43\,MHz. All modes with $m\ge2$ lie above 2.68\,GHz.

\subsubsection{Three-magnon splitting}

Three-magnon splitting requires modes near $f_d/2=1.30$\,GHz. The lowest mode of Eq.~\eqref{S:eq:KS} is at 2.125\,GHz.
The band minimum remains at 1.62\,GHz even for unpinned edges ($k_{y}\to0$). First-order Suhl processes are therefore
forbidden by energy conservation, consistent with the absence of spectral weight near 1.3\,GHz in the simulated
spectrum.

\subsubsection{Four-magnon scattering}

Two driven magnons scatter into a pair of modes $(\alpha,\beta)$ with an amplitude proportional to the overlap
\begin{equation}
O_{\alpha\beta}=\big\langle\psi_0^2\,\psi_\alpha\psi_\beta\big\rangle ,
\end{equation}
where $\psi_0$ is the driven mode, and all profiles are normalised to $\langle\psi^2\rangle=1$. For standing waves this
imposes $|l_\alpha-l_\beta|\in\{0,2\}$ and $|m_\alpha-m_\beta|\in\{0,2\}$. The pairs with $\Delta l=2$ exist only
through the non-uniformity of $\psi_0$. Pairs containing an $m\ge2$ mode cannot satisfy
$f_\alpha+f_\beta=2f_d=5.19$\,GHz, because the smallest such sum is $2.125+3.19=5.32$\,GHz. The relevant pairs are
therefore the degenerate pairs $(l,l)$ of the $m=1$ branch; the $\Delta l=2$ pairs lie at nearly the same detuning
with a smaller overlap.

For a pair detuned by $\Delta_l=f_{1,l}-f_d$ the parametric instability sets in at
\begin{equation}
n_{\mathrm{crit},l}=\frac{n_{c0}}{O_l}\sqrt{1+\left(\frac{2\pi\Delta_l}{\kappa_l}\right)^2},\qquad
n_{c0}=\frac{S\theta_{c0}^2}{2},\qquad \theta_{c0}^2=\frac{2\Delta H_k}{4\pi\Ms},
\label{S:eq:ncrit}
\end{equation}
where $\theta_{c0}$ is the extended-film second-order Suhl threshold \cite{GurevichMelkov1996}. We take the spin-wave linewidth equal to that of
the driven mode, $\kappa_l=\kappa_m$, so that $\Delta H_k=2\kappa_m/\gam=0.093$\,Oe, $\theta_{c0}=0.50^\circ$ and
$n_{c0}=4.1\times10^4$. A pair in exact resonance would therefore be unstable at the operating point, and the
protection comes entirely from the detuning. $O_l=1$ for the uniform mode and $O_l\simeq\langle\psi_y^4\rangle\simeq1.2$
for the simulated profile.

At the triple resonance [$f_d=(\omega_a-0.5\,\omega_b)/2\pi=2.5972$\,GHz] the nearest modes are $l=35$ at
$\Delta_l=+18.0$\,MHz and $l=34$ at $-23.3$\,MHz [Fig.~\ref{S:fig:suhl}(b)]. The backward-volume mode $l=2$, at
$-29.4$\,MHz, is antisymmetric along the beam and therefore absent from the linear spectrum under uniform excitation,
but it can still be excited parametrically in pairs; it is less dangerous than $l=35$ because of its larger detuning.
The $l=35$ pair gives $n_{\mathrm{crit}}/n_m=7.3$ (uniform mode) and 9.4 (simulated profile), i.e.\ a critical cone
angle of 5--6$^\circ$. The retuned drive of Sec.~\ref{S:sec:window} gives the same margin: at the anticrossing $l=34$ lies at
$\Delta_{34}=-17.7$\,MHz and $n_{\mathrm{crit}}/n_m=7.1$; at the optimum ($\He=384.5$\,Oe) $\Delta_{34}=-18.6$\,MHz and
$n_{\mathrm{crit}}/n_m\ge7.5$, a lower bound because $n_m$ there is below $7.9\times10^5$.
The driven magnons reduce $m_z$ and so shift the $l\simeq35$ modes by $\approx-0.8$\,MHz at $n_m=7.9\times10^5$
(cross-Kerr shift). This shift is small compared with $\Delta_l$.

\subsubsection{Unstable window and dependence on the geometry}

From Eq.~\eqref{S:eq:ncrit}, the device is unstable only if a comb mode lies within
$|\Delta_l|<(\kappa_m/2\pi)\sqrt{(O_l n_m/n_{c0})^2-1}=2.5$\,MHz of $f_d$ (1.9\,MHz for the simulated profile). This
window is small compared with the comb spacing of 41--43\,MHz.

\begin{figure*}[t]
\centering
\includegraphics[width=\textwidth]{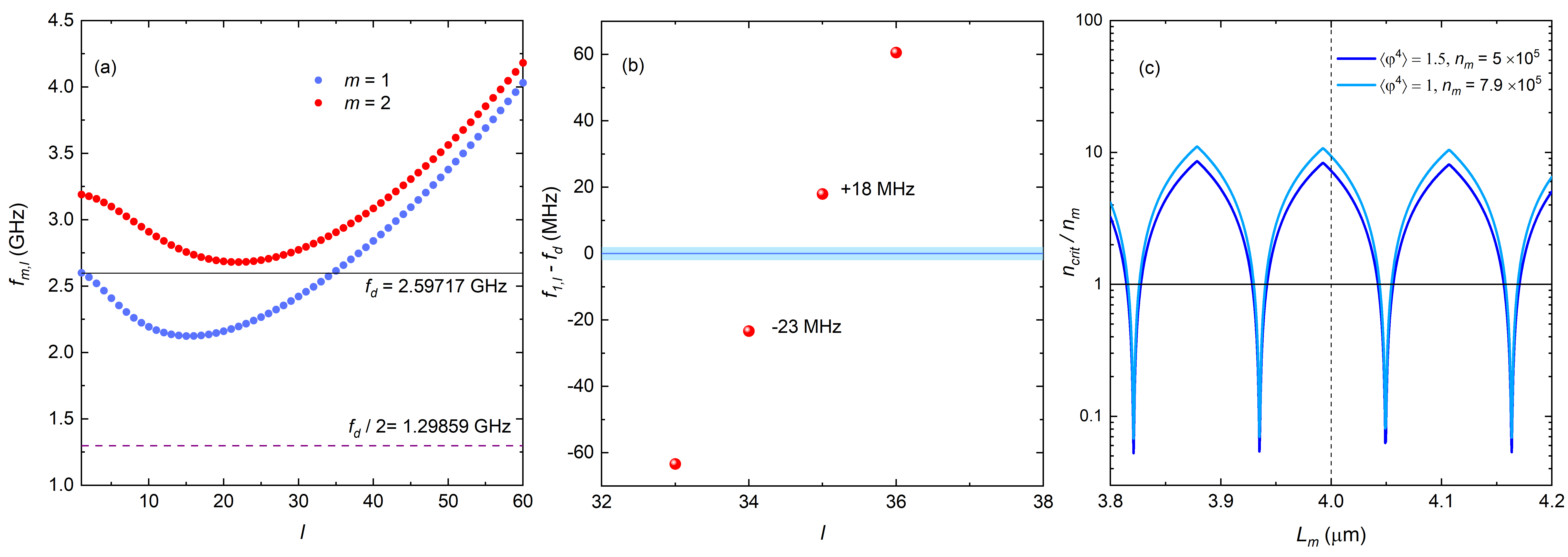}
\caption{Spin-wave spectrum and four-magnon stability of the Kerr-cancelled device, from Eq.~\eqref{S:eq:KS} with
$\Lm\times\wm\times t_m=4\,\mu\mathrm{m}\times650\,\mathrm{nm}\times40$\,nm, $4\pi\Ms=2463$\,G,
$A=3.7\times10^{-7}$\,erg\,cm$^{-1}$ and $H_i=133.0$\,Oe ($f_{1,1}=2.600$\,GHz).
(a)~Mode frequencies $f_{m,l}$ of the $m=1$ and $m=2$ branches. The solid line marks $f_d$ at the triple resonance and
the dashed line $f_d/2$.
(b)~Detuning $f_{1,l}-f_d$ of the exchange-branch modes near the crossing. The shaded band is the unstable window,
$|\Delta_l|<2.5$\,MHz.
(c)~Ratio of the four-magnon threshold to the operating magnon number for the most dangerous pair, versus the magnet
length, for the uniform mode ($n_m=7.9\times10^5$) and the simulated profile ($n_m=5.0\times10^5$). The device is
unstable below the horizontal line at the proposed operating powers. The dashed line marks the design length.}
\label{S:fig:suhl}
\end{figure*}

The position of the comb relative to $f_d$, however, depends strongly on the geometry and on the exchange constant:
\begin{itemize}
\item Changing $\Lm$ shifts the comb by $3.7$\,MHz per 10\,nm, a full period for every 114\,nm
[Fig.~\ref{S:fig:suhl}(c)].
\item Changing $\wm$ shifts the comb by $\approx0.6$\,MHz\,nm$^{-1}$.
\item A 3\% change in $A$ moves the comb by about half a period.
\item The bias field changes the comb position relative to $\omega_m$ by only 0.6\,MHz\,Oe$^{-1}$.
\end{itemize}
The design value $\Lm=4.00\,\mu$m happens to place $f_d$ near the middle of a gap. Given the uncertainty in $A$, the
pinning conditions and the lithography, however, this position should be regarded as a random variable: with the
comb position uniformly distributed, 11--14\% of devices would fall in an unstable window. The length of the magnet is
an almost free parameter, because changing $\Lm$ by half a period ($\pm57$\,nm) alters $\Vm$, $K_{\mathrm{eff}}$ and
$g_{mb}$ by about 1\%. A series of devices with $\Lm$ stepped by $\sim30$\,nm (four devices per period) therefore
guarantees that at least two of them operate at $|\Delta_l|\gtrsim10$\,MHz, i.e.\ $n_{\mathrm{crit}}/n_m\gtrsim4$. A device that
falls in an unstable window is easily identified experimentally: it shows an abrupt, power-threshold onset of
additional magnon damping, together with broadband noise in the reflected signal.

The estimate relies on three assumptions: pinned standing waves, the extended-film threshold coefficient in
Eq.~\eqref{S:eq:ncrit}, which is uncertain by a factor of order unity, and $\kappa_l=\kappa_m$. A twofold change in
$n_{c0}$ changes the width of the unstable window by the same factor, but leaves the conclusion unchanged: the
discreteness of the spectrum suppresses three-magnon splitting entirely and protects against four-magnon scattering,
except for a narrow, geometrically controllable set of coincidences.

\end{document}